\documentclass[twocolumn, times]{aastex63}

\newcommand{\purple}[1]{#1}

\newcommand{\thirteenco}{$^{13}$CO}

\usepackage[version=4]{mhchem}
\usepackage{multirow}
\usepackage{graphicx}
\usepackage{color}

\begin{document}


\title{\large{Edge-on Disk Tomography as a Test Bed for Protoplanetary Disk Chemistry: The Flying Saucer Revealed}}

\correspondingauthor{Liton Majumdar}
\email{liton@niser.ac.in, dr.liton.majumdar@gmail.com}

\author[0009-0008-2350-5876]{Parashmoni Kashyap}
\author [0000-0001-7031-8039] {Liton Majumdar}
\affiliation{Exoplanets and Planetary Formation Group, School of Earth and Planetary Sciences, National Institute of Science Education and Research, Jatni 752050, Odisha, India}
\affiliation{Homi Bhabha National Institute, Training School Complex, Anushaktinagar, Mumbai 400094, India}

\author[0000-0003-2341-5922]{Anne Dutrey}
\author[0000-0003-3773-1870]{St{\'e}phane Guilloteau}
\affiliation{Laboratoire d'Astrophysique de Bordeaux, Universit\'e de Bordeaux, CNRS, B18N, All\'ee Geoffroy Saint-Hilaire, F-33615 Pessac, France}

\author[0000-0001-6124-5974]{Karen Willacy} 
\affiliation{Jet Propulsion Laboratory, California Institute of Technology, 4800 Oak Grove Dr. Pasadena, CA, 91109, USA}

\author[0009-0003-8967-9522]{Coralie Foucher}
 \affiliation{Laboratoire d'Astrophysique de Bordeaux, Universit\'e de Bordeaux, CNRS, B18N, All\'ee Geoffroy Saint-Hilaire, F-33615 Pessac, France}

 \author[0009-0003-6480-8084]{Edwige Chapillon}
\affiliation{Institut de Radioastronomie Millimétrique (IRAM), 300 rue de la Piscine, F-38406 Saint-Martin d’Héres, France}
\affiliation{Laboratoire d'Astrophysique de Bordeaux, Universit\'e de Bordeaux, CNRS, B18N, All\'ee Geoffroy Saint-Hilaire, F-33615 Pessac, France}

\begin{abstract}

Edge-on protoplanetary disks resolve the radial and vertical structure of
planet-forming environments and test physicochemical disk models against
spatially resolved molecular emission. We present the coupled
physical-astrochemical model of the Flying Saucer, a nearly edge-on Class~II
disk, combining ALMA continuum, spectral energy distribution, and
molecular-line tomography of 9 tracers from the Edge-On Disk Study (EODS).
The framework links the three-phase gas-grain code \textsc{PEGASIS} to two
distinct dust populations, with synthetic emission reconstructed tomographically
using \textsc{DRIVE} and benchmarked against observed tomography. Strong dust
settling is favoured: 99.75\% of the dust mass resides in a large-grain
component truncated at $\sim$190~au, with a gas-to-dust ratio of $\sim$15.
The model reproduces vertical chemical stratification: DCN is concentrated near
the cold midplane, $\rm N_2D^+$ traces cold CO-depleted gas at larger radii,
while HCN, CN, and CS arise from the elevated molecular layer. \purple{Since DCN and
HCN arise from different vertical layers, their column density ratio does not
reflect local deuterium fractionation. $\rm N_2D^+$ and DCN show a
double-peaked radial morphology beyond the $\sim$190~au dust edge, revealing an
outer reservoir with severe CO depletion and efficient deuterium fractionation.
Reproducing this requires a radially varying C/O ratio with O depletion,
reflecting radial drift and altered grain-surface chemistry at the continuum
edge. CO emission alone cannot break the degeneracy between elemental depletion
and total gas mass; multi-tracer modelling of HCN, DCN, $\rm N_2D^+$, and CS
constrains both.} Edge-on molecular tomography reveals how the millimetre dust
edge drives chemical transitions, linking dust evolution to volatile reservoirs
for planet formation.

\end{abstract}


\section{Introduction} \label{sec:intro}

\purple{Protoplanetary disks are vertically and radially structured environments \citep{Lynden1974, Kenyon1987} in which the material available for planet formation is continuously redistributed \citep{Lynden1974} and chemically processed \citep{Aikawa1996, Aikawa1997}. Strong gradients in density, temperature, radiation field, and gas-grain interactions divide disks into chemically distinct regions, from cold, shielded midplanes dominated by molecular freeze-out to warmer and more strongly irradiated surface layers where molecules remain in the gas phase or are efficiently photoprocessed \citep{Chiang1997, Willacy1998, Aikawa1999}. The compositions of the gas and solids incorporated into forming planets therefore depend strongly on both their radial location and vertical origin within the disk \citep{Oberg2021review, Henning13}.} Directly resolving this two-dimensional physicochemical structure is consequently essential for understanding how the chemical inventory of a disk is transformed into planetary building blocks.

Observationally, however, recovering the vertical structure of protoplanetary disks remains challenging. High-angular-resolution ALMA observations of \purple{nearly face-on systems}, most notably the nearby T Tauri disk TW Hydra, have provided exceptionally detailed constraints on radial dust and molecular distributions \citep[e.g.,][]{Qi2004, Qi2013, Andrews2012, Andrews2016, Rosenfeld2012, Teague2017, Huang2018, Favre2018, Calahan2021, Cleeves2021}. In such systems, however, emission from different disk heights is projected onto approximately the same region of the sky, and the vertical structure must therefore be inferred primarily through modelling. For moderately inclined disks, molecular emitting surfaces can be geometrically reconstructed by exploiting the projected separation of emission from the near and far sides of the disk \citep{Pinte2018, Law2021, Paneque-Carreno2023}. \purple{These approaches have significantly advanced our understanding of the vertical thermal and chemical structures of both T Tauri and Herbig Ae disks \citep[e.g.,][]{Oberg2021, Zhang2021, Guzman2021, Izquierdo2022, Law2022, Law2023, Kashyap2024, Galloway-Sprietsma2025, Paneque2025, Kashyap2026}.}

Edge-on protoplanetary disks provide a fundamentally different and particularly powerful view of this vertical structure. When a disk is observed close to $90^{\circ}$ inclination, its vertical structure is projected directly onto the plane of the sky, allowing molecular emission arising from different heights above the midplane to be spatially distinguished. Edge-on disks therefore offer a natural laboratory for probing vertical temperature gradients, molecular freeze-out, photochemistry, and chemical stratification with substantially reduced geometric ambiguity \citep{Dutrey2017, Villenave2020}. This advantage comes with an important complication: each line of sight crosses material spanning a broad range of disk radii, potentially mixing physically and chemically distinct regions. In addition, the long path length through the disk can increase continuum and line optical depths and obscure emission from its inner regions \citep{Dutrey2017, Sturm2023, Guilloteau2025}. Extracting the intrinsic two-dimensional structure of an edge-on disk therefore requires combining spatial information with the disk kinematics \citep{Dutrey2017, Teague2017, Flores2021}.

The ``Flying Saucer'' (2MASS J16281370-2431391) \citep{Grosso2003, Dutrey2017, Ruez-Rodriguez2021} is an exceptional system to perform such an analysis. It is a Class II disk viewed at an inclination of $\sim88^{\circ}$ \citep{Dutrey2025} around a $0.60\,\mathrm{M}_{\odot}$ T Tauri star \citep{Simon2019} in the $\rho$ Ophiuchi dark cloud L1688. Its nearly edge-on orientation has already enabled several measurements that are difficult or impossible for disks viewed at lower inclinations. Taking advantage of the Flying Saucer appearing in silhouette against the extended CO $J=2-1$ emission of the background molecular cloud, \citet{Guilloteau2016} directly measured the temperature of large dust grains in the disk midplane. More recently, the first paper of the Edge-On Disk Study (EODS) series, \citet[][hereafter \purple{EODS I}]{Guilloteau2025}, simultaneously analysed continuum and CO emission to constrain the two-dimensional gas temperature structure. They inferred a relatively low \purple{millimetre continuum} optical depth of $\sim0.3$ (at 345 GHz) in the outer disk, indicating that severe dust obscuration does not prevent its vertical structure from being probed at these radii.

A particularly powerful aspect of edge-on disks is that their apparent line-of-sight mixing can be partially disentangled through Keplerian rotation. For a geometrically thin disk dominated by stellar gravity, the observed line-of-sight velocity provides information about the radial origin of the emitting material \purple{\citep{Dutrey2017, Teague2020, Flores2021}}. \citet{Dutrey2017} exploited this property to introduce a two-dimensional tomographic reconstruction technique that maps molecular emission in radius and height in the Flying Saucer disk and reported molecular stratification between CO and CS for the first time in this disk. \purple{\citet{Ruez-Rodriguez2021} indirectly traced molecular stratification in this disk by investigating the physical conditions at different vertical layers through non-LTE spectral analysis of CO, CN and CS.} Most recently, \citet{Dutrey2025}, as part of EODS III, applied molecular tomography to 25 transitions from 11 molecular species in the Flying Saucer. These observations revealed pronounced vertical chemical stratification, providing direct empirical information on where different molecules reside within the disk rather than constraining their distributions only through spatially integrated line emission.

The availability of such tomographic information creates an unusually stringent test for physicochemical disk models. A physical structure constrained primarily by continuum emission does not necessarily reproduce the gas temperature and density conditions controlling molecular chemistry, while models calibrated only against integrated molecular-line emission can reproduce observed fluxes despite incorrect spatial distributions. In an edge-on disk, tomography provides an additional and powerful constraint by requiring a chemical model to reproduce not only how much molecular emission is present, but also \emph{where in radius and height that emission originates}. Simultaneously reproducing the continuum morphology, molecular-line emission, and reconstructed molecular layers can therefore break important degeneracies between disk physical structure, molecular abundances, and excitation.

\purple{While several studies \citep[e.g.,][]{Sturm2023, Dartois2026, Ma2026} have jointly modelled multiwavelength SEDs, scattered-light images, and submillimeter continuum emission in edge-on disks, they did not incorporate gas-phase molecular tomography. The EODS III study analysis relied solely on radiative transfer calculations, without incorporating astrochemical modelling. The latter is crucial for interpreting the observed molecular distributions, as it provides insight into the chemical pathways and physical conditions responsible for shaping these spatial structures.}

In this work, we develop a unified physical and chemical model of the Flying Saucer disk to interpret its recently resolved molecular tomography. We combine the observational constraints from the EODS studies with the three-phase gas-grain astrochemical framework with deuterium fractionation \texttt{PEGASIS} to investigate whether a single disk structure and chemical model can reproduce the observed continuum at \purple{231 and 341 GHz}, molecular-line emission, and vertical molecular stratification.\purple{ This work represents the first ever effort to couple physical disk structure with astrochemical modelling while incorporating both submillimeter continuum data and multi-species molecular tomography for an edge-on system.} Our primary goal is to determine which physical and chemical conditions control the locations of the observed molecular layers and to identify where the model succeeds or requires additional physical or chemical processes. In this way, the Flying Saucer serves as a benchmark for testing how reliably modern astrochemical disk models recover the two-dimensional chemical architecture of planet-forming environments.

The paper is organized as follows. In Section~\ref{sec:observations}, we describe the continuum, molecular-line, and tomographic observational constraints adopted in this study. Section~\ref{sec:pegasis_disk_model} presents the \texttt{PEGASIS} disk model, including the adopted physical structure and astrochemical framework. In Section~\ref{sec:finding_best_model}, we describe our procedure for identifying the model that best reproduces the observational constraints. We discuss the resulting physical and chemical structure of the Flying Saucer disk and its broader implications in Section~\ref{sec:discussion}, and summarise our main conclusions in Section~\ref{sec:summary}.

\section{EODS Observations} \label{sec:observations}
We use ALMA data of the Flying Saucer disk under the project \#2023.1.00907.S (PI: O. Denis-Alpizar). The spectral setup includes 17 molecular lines spanning Bands 6 and 7, with angular resolutions ranging from 0.18$''$ to 0.5$''$ and spectral resolutions ranging from 0.04 to 0.2 km s$^{-1}$ (Table A.1 in EODS III). The reduction and imaging processes are presented in EODS I. The continuum images and SED in \purple{the 230 -- 345 GHz} range are also taken directly from EODS I. We also use complementary molecular line observations from ALMA Projects 2013.1.00387 \purple{(PI: St{\'e}phane Guilloteau)} and 2013.2.00163.S \purple{(PI: Michal Simon)} as presented in EODS III.

\section{Integrated PEGASIS Disk-Modelling Framework} \label{sec:pegasis_disk_model}

\begin{figure*}
    \centering
    \includegraphics[width=0.93\linewidth]{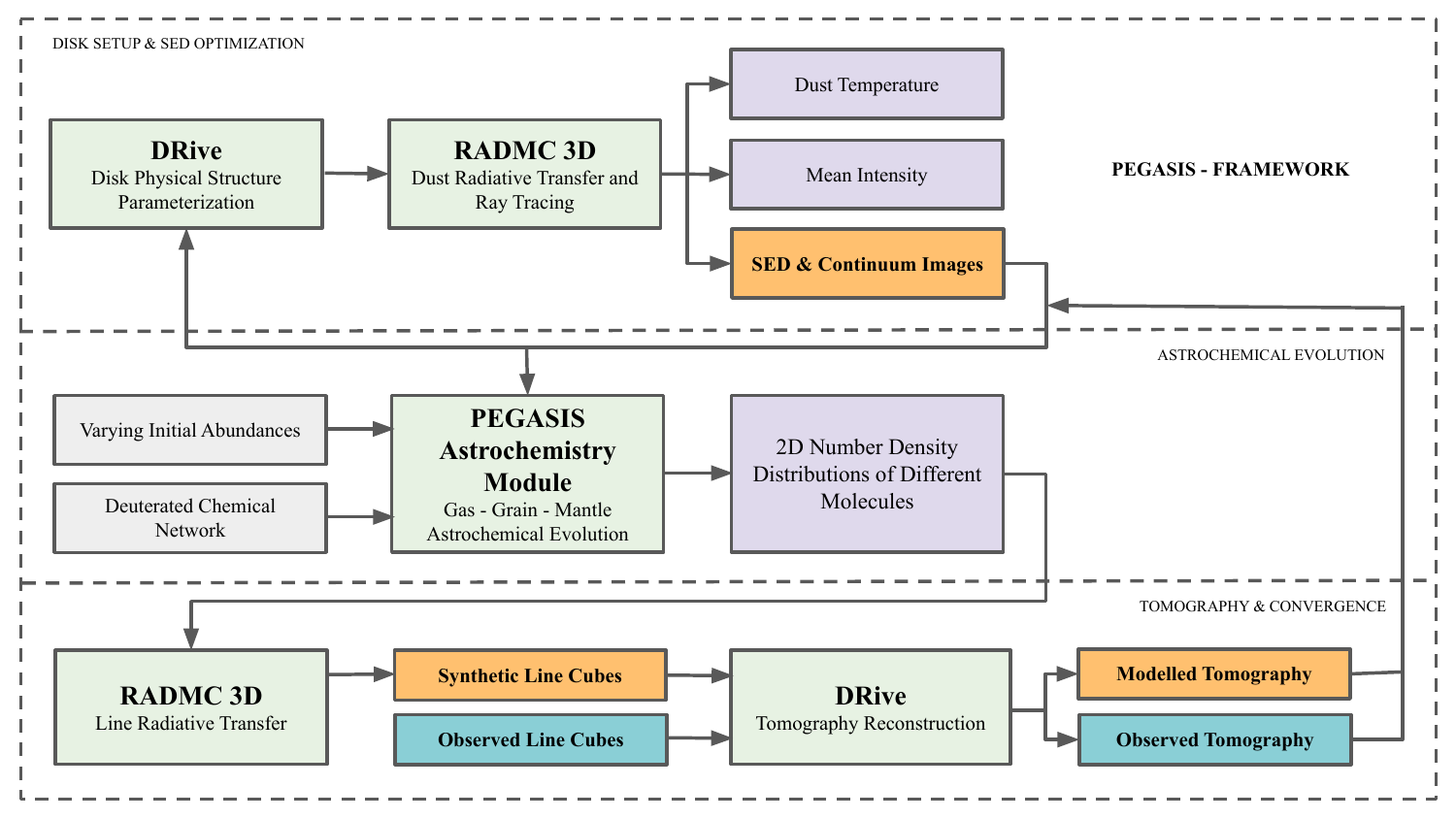}
    \caption{\texttt{PEGASIS} modelling framework for constructing and validating the physicochemical model of the Flying Saucer protoplanetary disk. The framework integrates \texttt{RADMC-3D} dust and molecular-line radiative transfer, \texttt{PEGASIS} astrochemical evolution, and \texttt{DRive}-based tomographic reconstruction. The dust structure is first constrained by the continuum emission and SED, after which the chemistry is evolved and synthetic molecular-line emission is generated and reconstructed tomographically. Direct comparison of the modelled and observed tomography provides a second feedback loop that further constrains the physical and chemical structure of the disk.}
    \label{fig:workflow}
\end{figure*}

To construct a comprehensive physicochemical model of the Flying Saucer disk, 
we adopt an integrated framework that links the dust and gas physical structures 
to a detailed astrochemical model including deuterium chemistry. We first 
constrain the dust density and temperature structure by benchmarking the model 
against continuum images at 231 and 341~GHz, together with the corresponding 
\purple{spectral energy distribution (SED) in the 230-350~GHz range}. Building on this dust structure, we 
constrain the gas density and temperature structure and evolve the chemistry 
using the three-phase astrochemical model \texttt{PEGASIS} 
\citep{Maitrey2025,Kashyap2026}, predicting the abundances of the molecular 
species detected by \citet{Dutrey2025}. We then generate synthetic 
molecular-line emission from the resulting physicochemical structure and 
reconstruct its radial and vertical emission distributions using 
\texttt{DRive} \citep{Kashyap2026}. These synthetic tomographic distributions 
are compared directly with the observed molecular tomography of 
\citet{Dutrey2025}, allowing the physical structure and chemistry to be tested 
simultaneously. The complete modelling workflow is summarized schematically 
in Figure~\ref{fig:workflow}, and its individual components are described in 
the following subsections.

\subsection{Disk Physics}
Our disk model consists of three mass components: a small-grain population, a large-grain population, and gas, following \citet{Kashyap2026}. Small grains are assumed to be well coupled to the gas, and their surface density profile follows a self-similar viscous disk solution with an exponential taper at large radii \citep{Lynden1974}:

\begin{align}
\Sigma_i(r) = \Sigma_{c,i} \left( \frac{r}{r_c}\right)^{-\gamma_i}
\exp \left[ - \frac{1}{2} \left(\frac{r}{r_c} \right)^{2-\gamma_i} \right]
\label{eq:sden_gas_sg}
\end{align}

 The gas and small-grain distributions extend to a radius of 300 au, consistent with the spatial extent inferred from CO and its isotopologue observations \citep{Dutrey2025, Guilloteau2025}. In contrast, the large-grain population is confined primarily within 190 au, as indicated by continuum observations \citep{Guilloteau2025}. The surface density of the large grains is described by a power-law profile multiplied by a custom taper that smoothly truncates the disk near its outer edge:
 \begin{align}
    \Sigma_i(r) = \Sigma_{c,lg} \left( \frac{r}{r_c}\right)^{-\gamma_lg}
    \left[ 1 + \exp{\left( \frac{r_{\text{au}} - 170}{12}\right)}\right]^{-1}
    \label{eq:sedn_lg}
 \end{align}

 The volume density distribution of each mass component is assumed to follow the solution for hydrostatic pressure equilibrium in a vertically isothermal disk:
\begin{align}
    \rho_i(r,z) = \frac{\Sigma_i (r)}{\sqrt{2\pi} H_i(r)} \exp{\left[ - \frac{1}{2} \left(\frac{z}{H_i(r)} \right)^2 \right]}
\end{align}
\noindent
where $z$ is the vertical height above the midplane and $H_i(r)$ is the scale height of the $i$th component, parameterized as
\begin{align}
    H_i(r) = H_{0,i} \left( \frac{r}{r_0}\right)^{\psi_i} \label{eq:scale_height}
\end{align}
Here, $H_{0,i}$ is the scale height at radial distance $r_0$ and $\psi_i$ is the flaring index.

Each dust population follows the Mathis–Rumpl–Nordsieck (MRN) size-dependent number density distribution, $n(a) \propto a^{-3.5}$ \citep{Mathis1977}. Following \citet{Kashyap2026}, we adopt a minimum grain size of $a_{\text{min}} = 0.005 \,\mu$m for both populations, while the maximum grain sizes for the small and large grain populations are set to $1\,\mu$m and $1$ mm, respectively. In our model, small grains are composed of 62.5\% Mg${0.7}$Fe${0.3}$SiO$3$ and 37.5\% graphite, resulting in an effective material density of $2.62\,\mathrm{g\,cm^{-3}}$. The large grain population is assumed to consist of 58.125\% Mg${0.7}$Fe${0.3}$SiO$_3$, 34.875\% graphite, and 7\% crystalline water ice, yielding an effective material density of $2.32\,\mathrm{g\,cm^{-3}}$. These compositions are chosen such that the resulting dust opacities are consistent with the values constrained by \citet{Guilloteau2025}. We compute wavelength-dependent dust opacities for each population (Figure \ref{fig:physical_disk_opacity}) using Mie theory with the \texttt{optool} package \citep{Dominik2021}.

We compute a representative grain size for each population from the averaged grain surface area \citep[see Eqs.~15 and 16 in][]{Kashyap2026}, since the chemistry is controlled by the effective number of chemical sites per unit surface area. The number-density-weighted effective grain size at each grid point is then provided as input to the chemical model.

The Flying Saucer is a protoplanetary disk surrounding a T Tauri star with $T_\star = 3900$ K, $L_\star = 0.75\,L_\odot$, and $M_\star = 0.58\,M_\odot$ \citep{Grosso2003, Simon2019, Gavino2021}. Using the dust density structure and wavelength-dependent grain opacities, we perform Monte Carlo dust radiative transfer with \texttt{RADMC-3D} \citep{RAMC3D} to compute the temperature of each dust population separately, assuming blackbody radiation from the central star. An effective dust temperature ($T_{d,\text{eff}}$) at each grid point is then derived using the Stefan–Boltzmann law \citep[Eq.~8 in][]{Kashyap2026} for use in the chemical model.

The gas temperature distribution is adopted from \citet{Guilloteau2025} and is further refined to reproduce the observed molecular line tomography. In this model, the gas disk is vertically divided into two layers: a midplane layer and an atmospheric layer, connected through a cosine transition function, \purple{a prescription introduced by \citet{Dartois2003}}. The radial profiles of the atmospheric ($T_{\text{a}}$) and midplane ($T_{\text{m}}$) temperatures follow power-law distributions:

\begin{align}
T_{\text{a}}(r) &= T_{0,\text{a}} \left( \frac{r}{r_0} \right)^{-q_{\text{a}}} \\
T_{\text{m}}(r) &= \min \left( T_{\text{a}}(r), , T_{0,\text{m}} \left( \frac{r}{r_0} \right)^{-q_{\text{m}}} \right)
\end{align}

The two-dimensional gas temperature distribution in the disk is then given by

\begin{align}
T_g(r,z) = (T_{\text{m}}(r) - T_{\text{a}}(r))
\left( \cos{\frac{\pi z}{2 z_q H_T(r)}} \right)^{2\delta}
+ T_{\text{a}}(r)
\end{align}
\noindent
for $z < z_q$, while $T_g(r,z) = T_{\text{a}}(r)$ for $z \ge z_q$. Here, $H_T$ is the gas temperature scale height, which is independent of the gas density scale height and follows the same power-law parameterisation as given in Eq.~\eqref{eq:scale_height}. 

\begin{figure*}
    \centering
    \includegraphics[width=\linewidth]{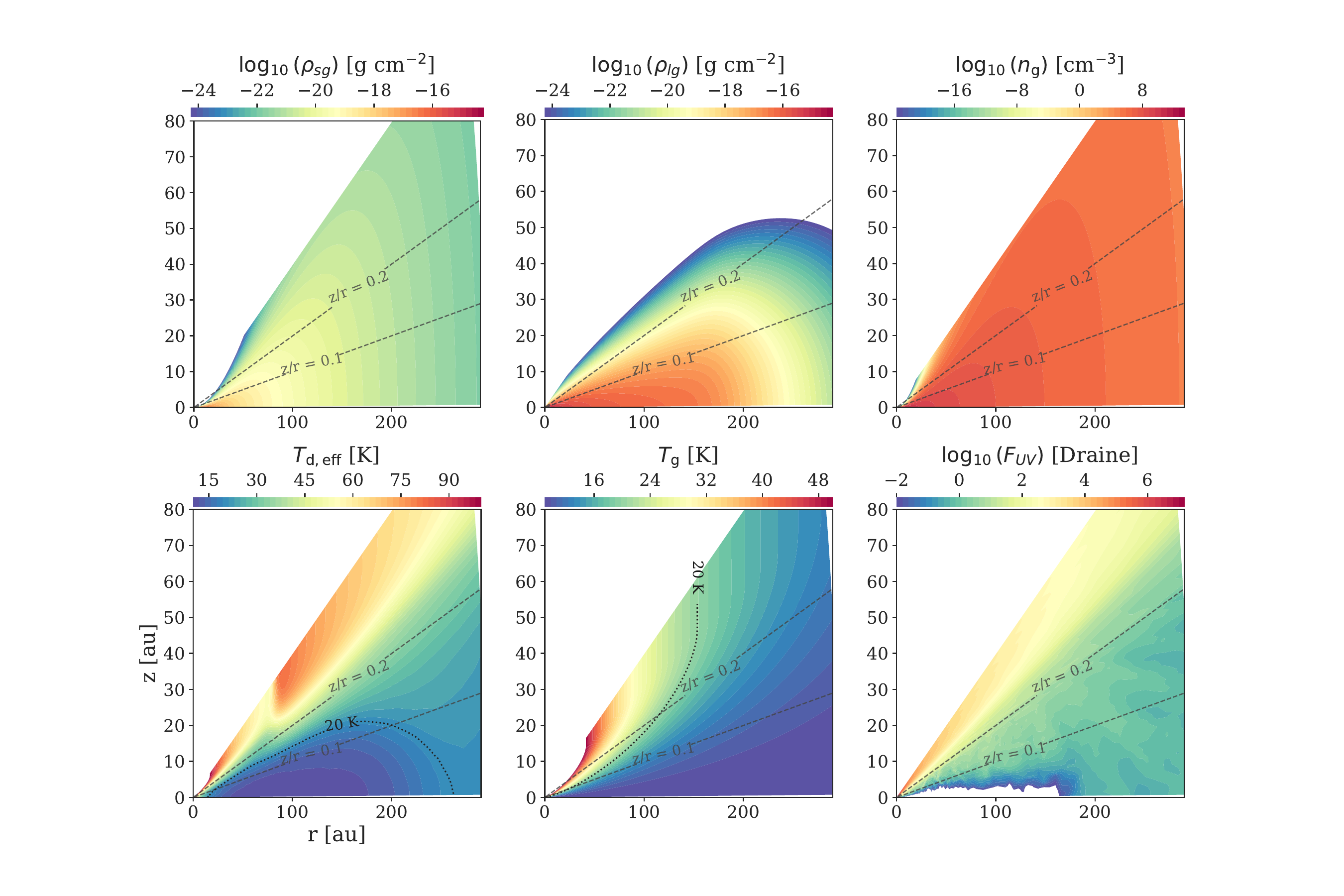}
    \caption{Physical structure of the edge-on Flying Saucer disk derived from our observation-guided modelling, reproducing the observed dust continuum (Figure \ref{fig:cont_comparison}), SED (Figure \ref{fig:physical_disk_SED}), and overall molecular tomography (Figures \ref{fig:tomo_obs}, \ref{fig:tomo_model} and \ref{fig:tomo_res}) when coupled with the \texttt{PEGASIS} astrochemical model.}
    \label{fig:phy_struc}
\end{figure*}

Section \ref{sec:finding_best_model} details how the best-fit physical structure was determined. The corresponding numerical parameters are listed in Table \ref{tab:physical_model}, and the final structure is illustrated in Figure \ref{fig:phy_struc}.

\subsection{Disk Chemistry} \label{sec:disk_chemistry}
We compute three-phase chemistry within the disk using the astrochemical code \texttt{PEGASIS} \citep{Maitrey2025} in a 1+1D framework \citep{Kashyap2026}. For the fixed physical structure described above, the code evolves molecular abundances while accounting for interactions between the gas phase, grain surfaces, and grain mantles, which are crucial in protoplanetary disk environments \citep[e.g.,][]{Oberg2009}. In this work, we adopt a chemical network based on \texttt{KIDA 2014} \citep{KIDA2014}, extended with deuterated species containing up to six atoms \citep{Kashyap2024}, along with additional deuterium fractionation reactions from \citet{Albertsson2013}. The resulting chemical network comprises 950 gas-phase species, 457 grain-surface species, and 457 grain-mantle species, interconnected by 38,177 gas-phase reactions and 19,911 grain surface and mantle reactions. The initial abundances are mostly assigned in elemental species apart from \ce{H2} and \ce{HD} and are adopted from Table~7 of \citet{Kashyap2024}. We vary the initial oxygen abundance to mimic environments with different elemental carbon-to-oxygen (C/O) ratios. Our model includes three sources of ionisation within the disk: cosmic ray ionisation (CRI), X-ray ionisation, and ionisation by short-lived radionuclides \citep{Kashyap2026}. We assume an inheritance scenario in which the initial elemental abundances first evolve in a molecular cloud environment similar to that described in \citet{Kashyap2024,Kashyap2026} for 1 Myr. The resulting molecular abundances are then adopted as the initial conditions for the disk chemistry, which is subsequently evolved for 1 Myr.

\begin{deluxetable}{lc}
    \tablecaption{Parameter Prescription of the Disk Physical Model\label{tab:physical_model}}
    \tablehead{
\colhead{Parameter Description} & \colhead{Values}}
\startdata
Characteristic radius, $r_c$ [au] & 86.24 \\
Reference radius, $r_0$ [au] & 100 \\
Inner boundary of the disk, $r_{\text{in}}$ [au] & 1 \\
Outer boundary of the disk, $r_{\text{out}}$ [au] & 300 \\
Gas surface density at $r_c$, $\Sigma_{c,g}$ [g cm$^{-2}$] & 0.360\\
Gas surface density exponent, $\gamma_g$ & 1 \\
Gas Scale height at $r_0$, $H_{0,g}$ [au] & 14.14 \\
Flaring index for gas, $\psi_{g}$ & 1.9 \\
Small grain surface density at $r_c$, $\Sigma_{c,sg}$ [g cm$^{-2}$] & $6.008 \times 10^{-5}$\\
Small grain surface density exponent, $\gamma_{sg}$ & 1 \\
Small grain scale height at $r_0$, $H_{0,sg}$ [au] & 14.14 \\
Flaring index for small grain, $\psi_{sg}$ & 1.9 \\
Large grain surface density at $r_c$, $\Sigma_{c,lg}$ [g cm$^{-2}$] & $9.603 \times 10^{-3}$\\
Large grain surface density exponent, $\gamma_{lg}$ & 0.12 \\
Large grain Scale height at $r_0$, $H_{0,lg}$ [au] & 5.09 \\
Flaring index for large grain, $\psi_{lg}$ & 0.86 \\
Atmospheric gas temperature at $r_0$, $T_{0,a}$ [K] & 27 \\
Midplane gas temperature at $r_0$, $T_{0,m}$ [K] & 9 \\
Power law exponent for $T_a$, $q_{a}$ & 0.8 \\
Power law exponent for $T_m$, $q_{m}$ & 0 \\
Gas temperature gradient steepness, $\delta$ & 1\\
Transition coefficient, $z_q$ & 2.5\\
Gas temperature scale height at $r_0$, $H_{0,T}$ [au] & 19.1\\
Flaring index for $H_T$ & 0.3\\
\enddata
\end{deluxetable}

\subsection{Disk Tomography} \label{sec:tomography}

We adopt the two-dimensional number-density distributions of the molecular species predicted by our chemical model and perform molecular-line radiative-transfer calculations with \texttt{RADMC-3D} to generate synthetic spectral-line image cubes. We then reconstruct the corresponding tomographic 
distributions from these synthetic cubes using our implementation of the \citet{Dutrey2017} algorithm, incorporated into our in-house disk-analysis package \texttt{DRive} \citep{Kashyap2026}. Applying the same tomographic reconstruction procedure to the modelled and observed emission enables a direct comparison of the molecular emission in both radius and height, providing a two-dimensional test of the underlying disk chemistry. 
\purple{Because we sample both optically thick and thin emission, we did not apply any correction for deviations from the Rayleigh-Jeans regime, consistently on data and model results.} 

\section{Observation-Guided Model Constraints}\label{sec:finding_best_model}
\subsection{Constraining the Physical Structure}
\label{sec:opt_phy_struc}

Our physical framework builds on the parametric modelling and observational 
constraints established in EODS I and EODS III. These studies provide the 
basis for the disk density and temperature structure adopted here, but do not 
explicitly couple the physical structure to a detailed astrochemical model. 
To capture the effects of dust evolution on gas--grain chemistry, we extend 
this framework by introducing two distinct dust populations 
\citep{Gavino2021}. The small- and large-grain populations each follow an 
MRN size distribution, with maximum grain radii of 1~$\mu$m and 1~mm, 
respectively. The small grains are assumed to remain dynamically coupled to 
the gas, whereas the large grains are allowed to have an independent spatial 
distribution, thereby accounting for their stronger vertical settling and 
radial evolution.

A systematic exploration of the full parameter space using Bayesian inference 
or least-squares minimisation is computationally prohibitive, as each model 
requires a complete astrochemical calculation followed by molecular-line 
radiative transfer and tomographic reconstruction. We therefore adopt an 
iterative, observation-guided approach. Starting from the physical constraints 
established in EODS I and EODS III, we progressively adjust the dust and gas 
structure to reproduce the continuum emission and SED, molecular-line emission, 
and the radial and vertical tomographic distributions of the observed molecular 
tracers. In this way, the continuum and molecular observations provide 
complementary constraints on the physical structure subsequently used for the 
astrochemical modelling.

\begin{figure*}
    \centering
    \includegraphics[width=\linewidth]{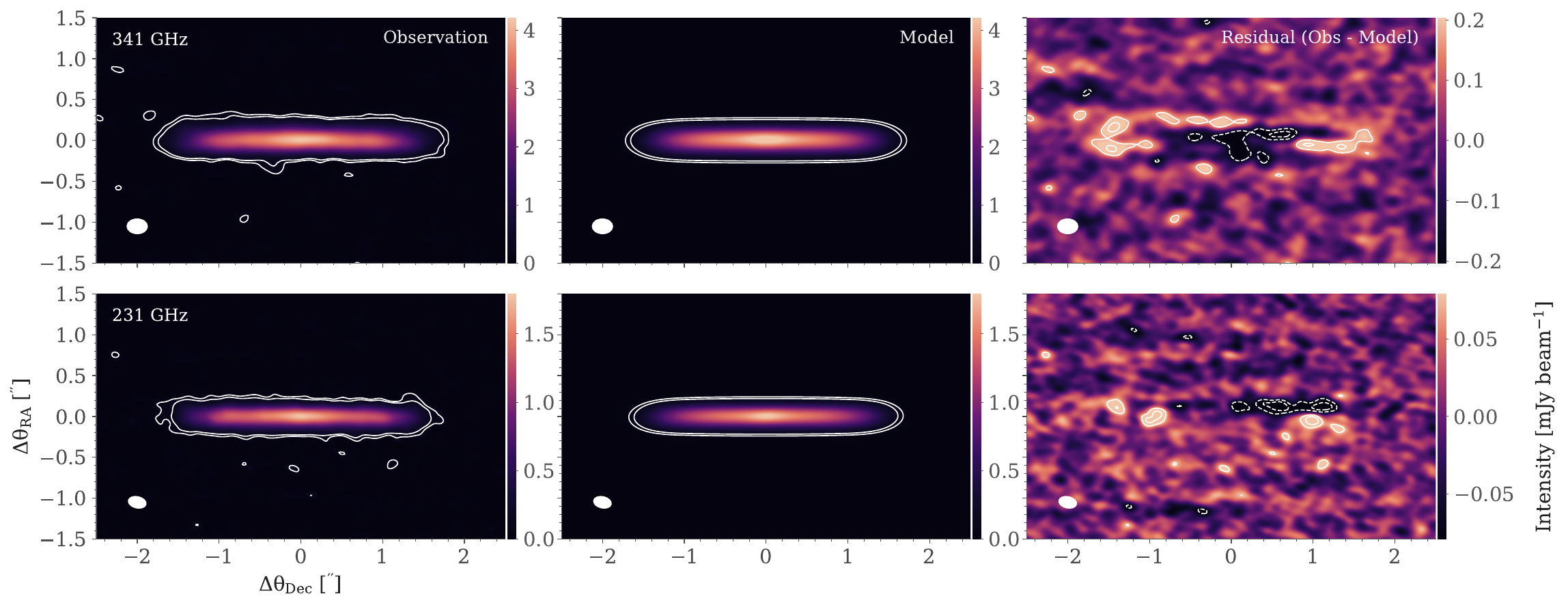}
    \caption{Comparison of the observed and modelled continuum images at 341 and 231 GHz. The first and second rows show the 341 and 231 GHz continuum images, respectively. From left to right, the panels present the observed image, the best-fit model, and the residual image (Observation - Model).  The solid white contours indicate the $3\sigma$ and $5\sigma$ emission levels, while the dashed white contours represent the $-3\sigma$ and $-5\sigma$ levels in all panels. Here, $\sigma$ denotes the rms noise, which is 0.058 and 0.026 mJy beam$^{-1}$ at 341 and 231 GHz, respectively.} 
    \label{fig:cont_comparison}
\end{figure*}

\begin{figure}
        \centering
        \includegraphics[width=0.92\linewidth]{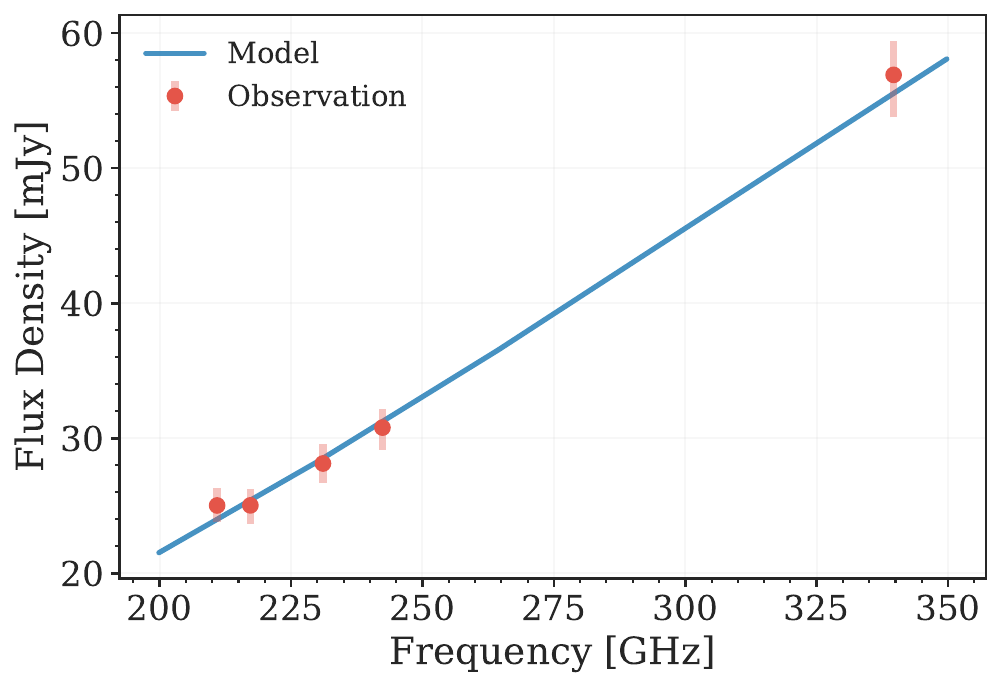}
        \caption{Comparison of the observed spectral energy distribution \citep{Guilloteau2025} with that predicted by our best-fit model.}
        \label{fig:physical_disk_SED}
\end{figure}

\begin{figure}
        \centering
        \includegraphics[width=1.0\linewidth]{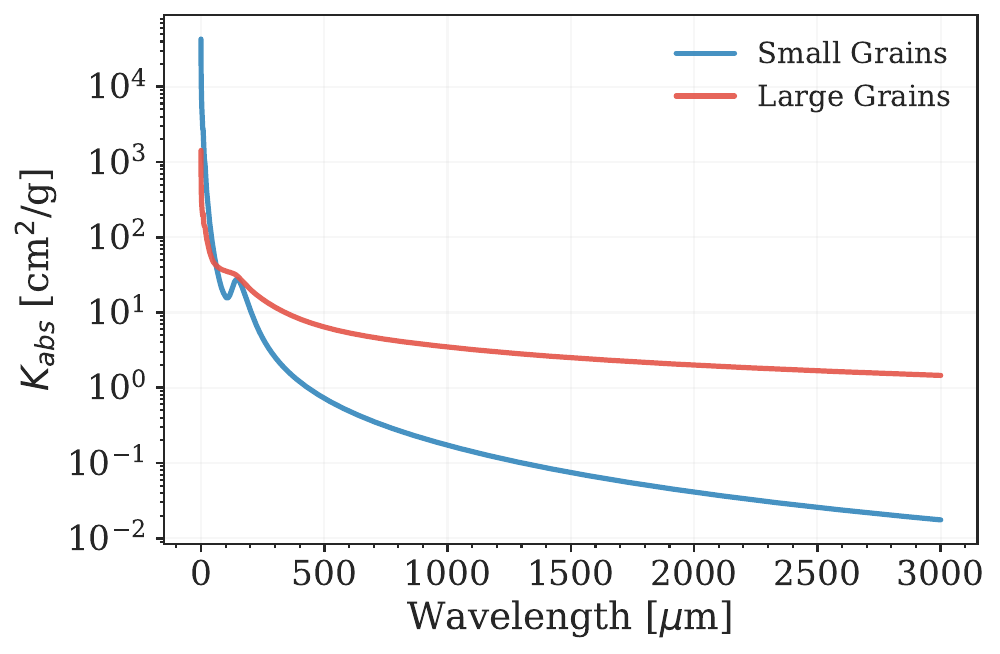}
        \caption{Wavelength variation of dust opacities adopted for the small- and large-grain populations in our model.}
        \label{fig:physical_disk_opacity}
\end{figure}

\paragraph{Dust Continuum and SED}
Reproducing the 231 and 341 GHz continuum images and the corresponding SED simultaneously required a total dust mass of $1.21 \times 10^{-4} \text{ M}_\odot$, which was distributed between small and large grains. For face-on or moderately inclined disks, the continuum is primarily sensitive to the large grains that make up the bulk of the disk. In edge-on disks, however, the vertical separation between populations is directly observable because small grains have a higher scale height than settled large grains. This makes the continuum and SED highly sensitive to the exact mass distribution between the two populations. However, a degeneracy exists between the small grain mass and its scale height. Increasing either the small-grain mass or its scale height enhances the optical depth of the disk atmosphere, producing similar effects on the continuum and SED. Since small grains and gas are dynamically coupled in our model, we set the small grain scale height equal to the gas scale height, which is independently constrained via molecular line observations. Our sensitivity trials reveal that the continuum and SED are noticeably affected by even a 0.1\% variation in the fraction of the total dust mass allocated to small grains. Our final model allocates just 0.25\% of the total dust mass to these small grains. 
A comparison between the observed and modelled continuum images is shown in Figure~\ref{fig:cont_comparison}, while the corresponding comparison of the spectral energy distribution (SED) is presented in Figure~\ref{fig:physical_disk_SED}.

\paragraph{CO Isotopologues and Gas Mass}
The gas and dust structure of the Flying Saucer disk is seen in silhouette against the background CO $J=2-1$ emission originating from the $\rho$ Ophiuchi molecular cloud. This configuration results in severe background contamination, rendering the primary CO $J=2-1$ transition unreliable for constraining the properties of the gas disk \citep{Guilloteau2016}. To resolve this, we benchmark our astrochemical model using the less abundant isotopologues $^{13}$CO and C$^{18}$O, which are less affected by cloud contamination. Because our chemical network does not explicitly include carbon isotope chemistry, we calculate the number densities of these isotopologues by scaling the total predicted CO abundance. We assume standard interstellar medium (ISM) abundance ratios of $[\text{CO}]/[^{13}\text{CO}] = 70$ and $[\text{CO}]/[\text{C}^{18}\text{O}] = 560$ \citep{Nomura23}. Simultaneously matching the observed line emission for these isotopologues requires a total disk gas mass of $1.82 \times 10^{-3} \text{ M}_{\odot}$. Combined with the estimated dust mass, this yields a gas-to-dust mass ( $\gamma_{gd}$) ratio of 15, which is significantly lower than the canonical ISM value of 100. We attempted to maintain a standard  $\gamma_{gd}$ ratio of 100 by reducing the gas scale height, but this configuration overproduced the C$^{18}$O emission by several times the observed value. Furthermore, a smaller scale height failed to reproduce the observed radial distributions of key molecular tracers like N$_2$D$^+$ and DCN.

\paragraph{Gas Temperature Structure}

The gas-temperature structure adopted from EODS I does not simultaneously 
reproduce the observed tomography of the CO isotopologues and the deuterated 
species. With the original temperature prescription, the modelled CO and 
isotopologue emission extends to $\sim300$~au, whereas the observed emission 
is concentrated predominantly within $\sim100$--150~au. We first explored 
whether this discrepancy could be attributed to the radial density structure 
by reducing the characteristic radius, $r_{\rm c}$, in the surface-density 
profiles (Eqs.~\eqref{eq:sden_gas_sg} and \eqref{eq:sedn_lg}), but this 
produced little change in the CO tomography. Instead, increasing the 
power-law exponent of the atmospheric temperature profile to $q_{\rm a}=0.8$ 
substantially improves the agreement with the observed radial extent of CO 
and its isotopologues.

The deuterated species provide an additional and particularly sensitive 
constraint on the temperature structure of the colder disk regions. 
N$_2$D$^+$ preferentially traces cold, CO-depleted gas, whereas DCN can form 
through both cold fractionation involving H$_2$D$^+$ and warmer 
hydrocarbon-mediated pathways, as also predicted by our chemical model. 
Observationally, DCN peaks at $\sim100$~au, while N$_2$D$^+$ shows a 
weaker inner peak near $\sim75$~au and a stronger outer peak near 
$\sim200$~au. With the original EODS I temperature structure, however, the 
inner N$_2$D$^+$ component is strongly overproduced and the DCN emission 
peaks farther out, at approximately 200~au. This contrasting behaviour 
indicates that the adopted inner-disk temperature is too low to suppress 
N$_2$D$^+$ while maintaining sufficient DCN production at smaller radii.

To reconcile these distributions, we reduce the flaring index of the thermal scale height, $H_T$, to 0.3. This lowers the height of the warm layer and consequently increases the temperature closer to the midplane in the 
inner disk, shifting the DCN emission inward while suppressing the excess inner N$_2$D$^+$. We also explored variations in the atmospheric temperature parameters $T_{0,\rm a}$ and $q_{\rm a}$, but these changes alone could not 
simultaneously reproduce the observed distributions of the two deuterated tracers. The principal chemical constraint is therefore a warmer inner midplane within $\sim80$~au. In our adopted parameterisation, this is achieved by lowering the transition height of the warm layer; a similar thermal 
structure could instead be produced by allowing the midplane temperature to increase toward smaller radii rather than remain radially constant. \purple{The final temperature structure is shown in the middle panel of the bottom row in Figure \ref{fig:phy_struc} and the corresponding parameters are presented in Table \ref{tab:physical_model}. A comparison between the temperature structures from EODS I and this study is shown in Figure \ref{fig:temp_comp_eodsI_vs_kashayp}.}

The resulting temperature structure differs from that inferred from the 
radiative-transfer modelling of optically thick $^{12}$CO emission in EODS I 
and EODS III. Rather than indicating inconsistent observational constraints, 
this difference reflects, at least in part, the limitations of representing 
the disk temperature with a single global parametric form. The optically 
thick CO emission primarily constrains the temperature over 
$\sim80$--220~au, while the temperature at smaller and larger radii is more 
dependent on extrapolation of the adopted functional form. The molecular 
tomography provides complementary constraints by sampling species that arise 
from different radial and vertical regions of the disk. In particular, 
beyond $\sim200$~au, the chemical modelling favours a steeper decline in the 
atmospheric temperature than the global CO radiative-transfer model, where 
temperature and opacity become increasingly degenerate at large radii.

\subsection{Tomographic Comparison with Observations}

\begin{figure*}
    \centering
    \includegraphics[width=\linewidth]{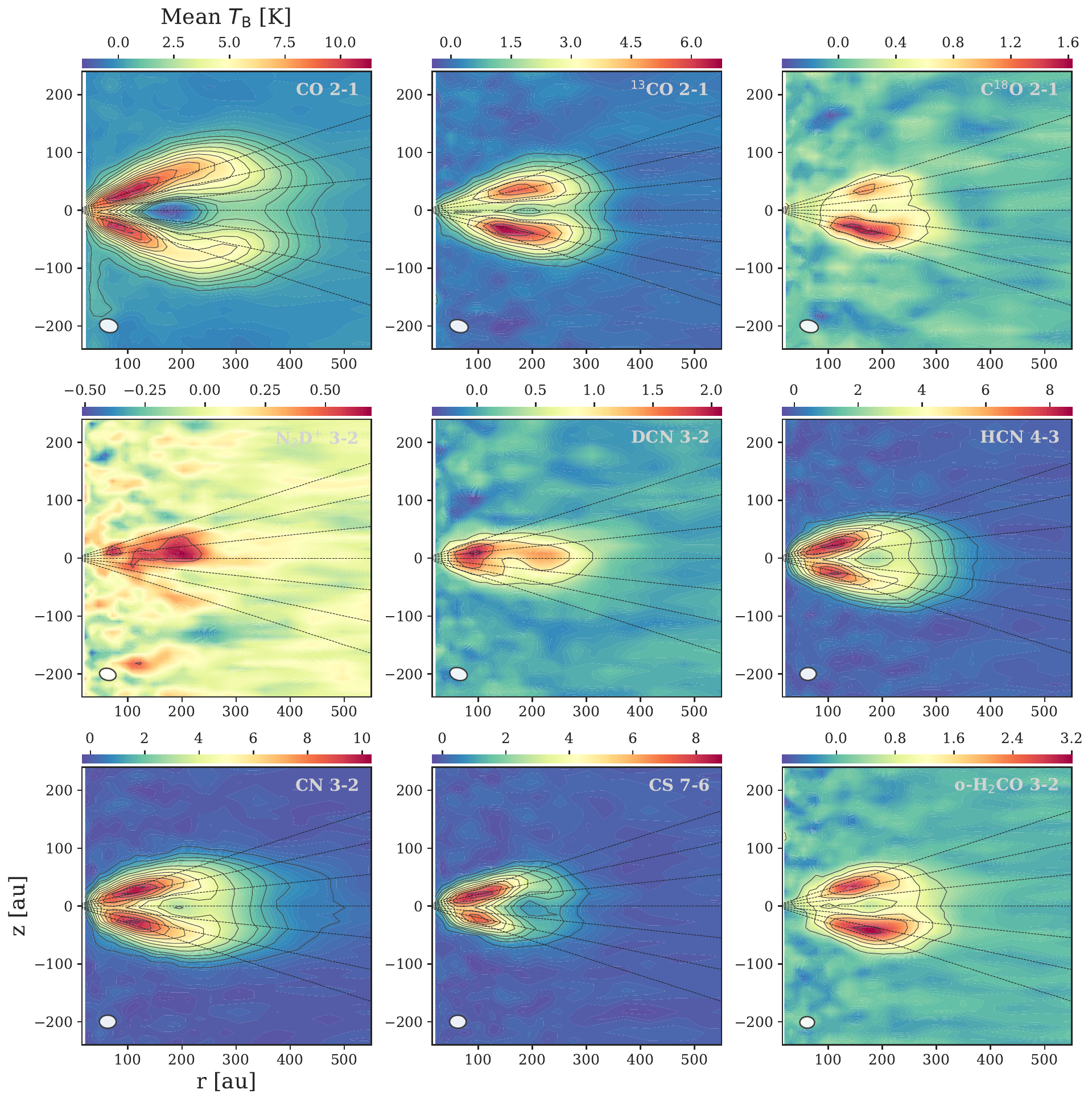}
    \caption{Tomographic reconstructions of the observed molecular line emission for the transitions presented by \citet{Dutrey2025} generated with our disk analysis code \texttt{DRive}. The dashed curves indicate surfaces of constant (z/r), with the midplane corresponding to (z/r = 0). Successive curves above and below the midplane represent (z/r = $\pm0.1$), ($\pm0.2$), and ($\pm0.3$). Black contours trace the molecular emission at brightness temperatures of 0.5, 1.0, 1.5, 2.0, 3–10 K in 1 K intervals, and 12-30 K in 2 K intervals. \purple{We have used the Rayleigh-Jeans approximation to calculate the brightness temperature.} The beam size of the original images from which tomography is constructed is indicated with an ellipse at the bottom right corner in each panel.}
    \label{fig:tomo_obs}
\end{figure*}

For a nearly edge-on disk such as the Flying Saucer, conventional radial 
emission profiles are difficult to interpret because each line of sight 
intersects material spanning a range of disk radii. The Keplerian velocity 
field, however, allows the observed molecular-line emission to be reconstructed 
tomographically as a function of both radius and height 
\citep{Dutrey2017,Dutrey2025}. We apply this reconstruction to the reduced 
molecular-line data cubes presented by \citet{Dutrey2025}, obtaining the 
observational tomographies shown in Figure~\ref{fig:tomo_obs}. These maps 
provide a direct view of the radial and vertical emission morphology of each 
molecular tracer and form the observational reference against which our 
chemical models are evaluated.

\begin{figure*}
    \centering
    \includegraphics[width=\linewidth]{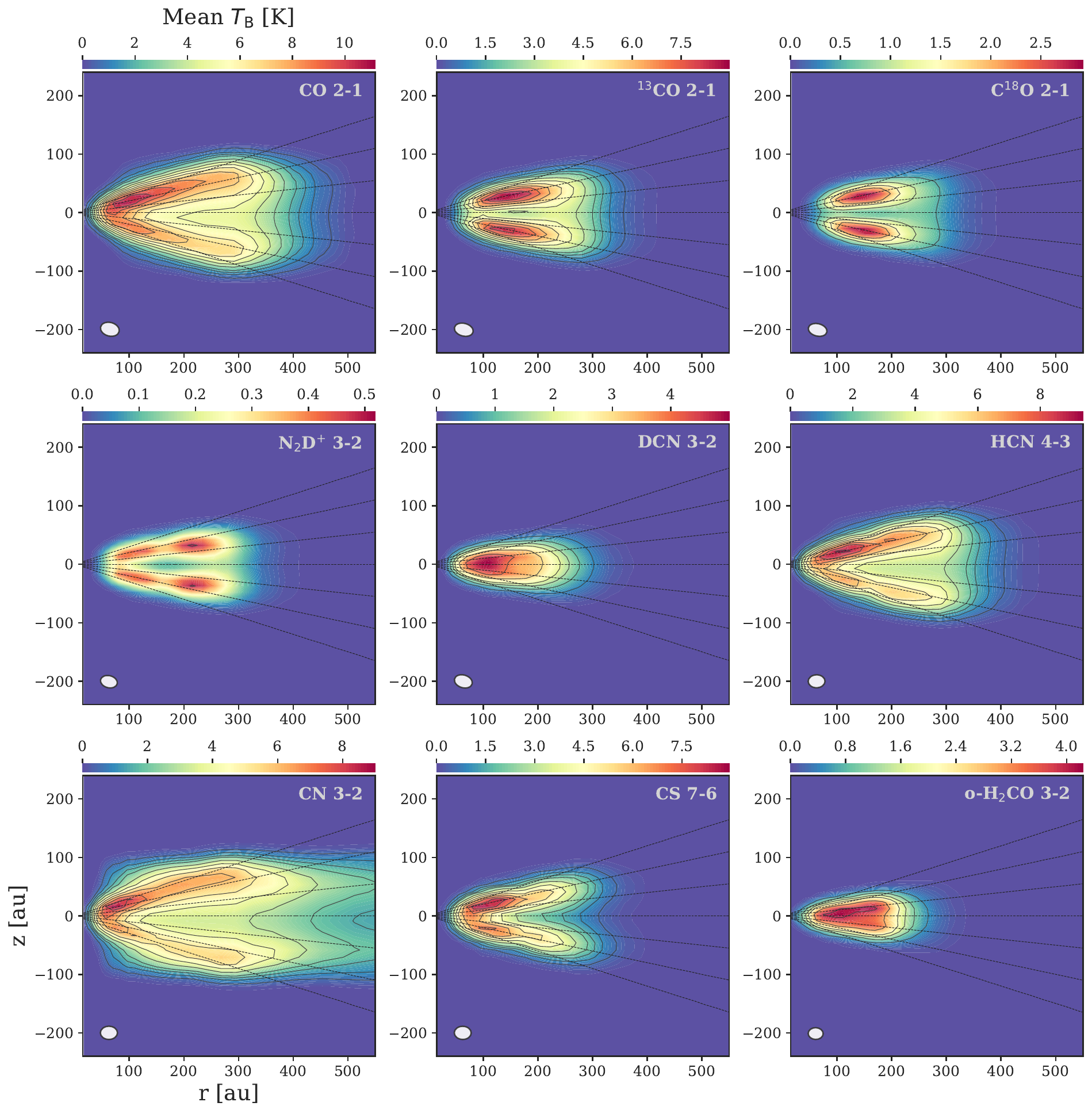}
    \caption{Modelled molecular-line tomography of the Flying Saucer disk, generated from our physical and chemical model and reconstructed using \texttt{DRive}. The molecular transitions, $z/r$ surfaces, beam-size indications and brightness-temperature contours are the same as in 
    Figure~\ref{fig:tomo_obs}.}
    \label{fig:tomo_model}
\end{figure*}

\begin{figure*}
    \centering
    \includegraphics[width=\linewidth]{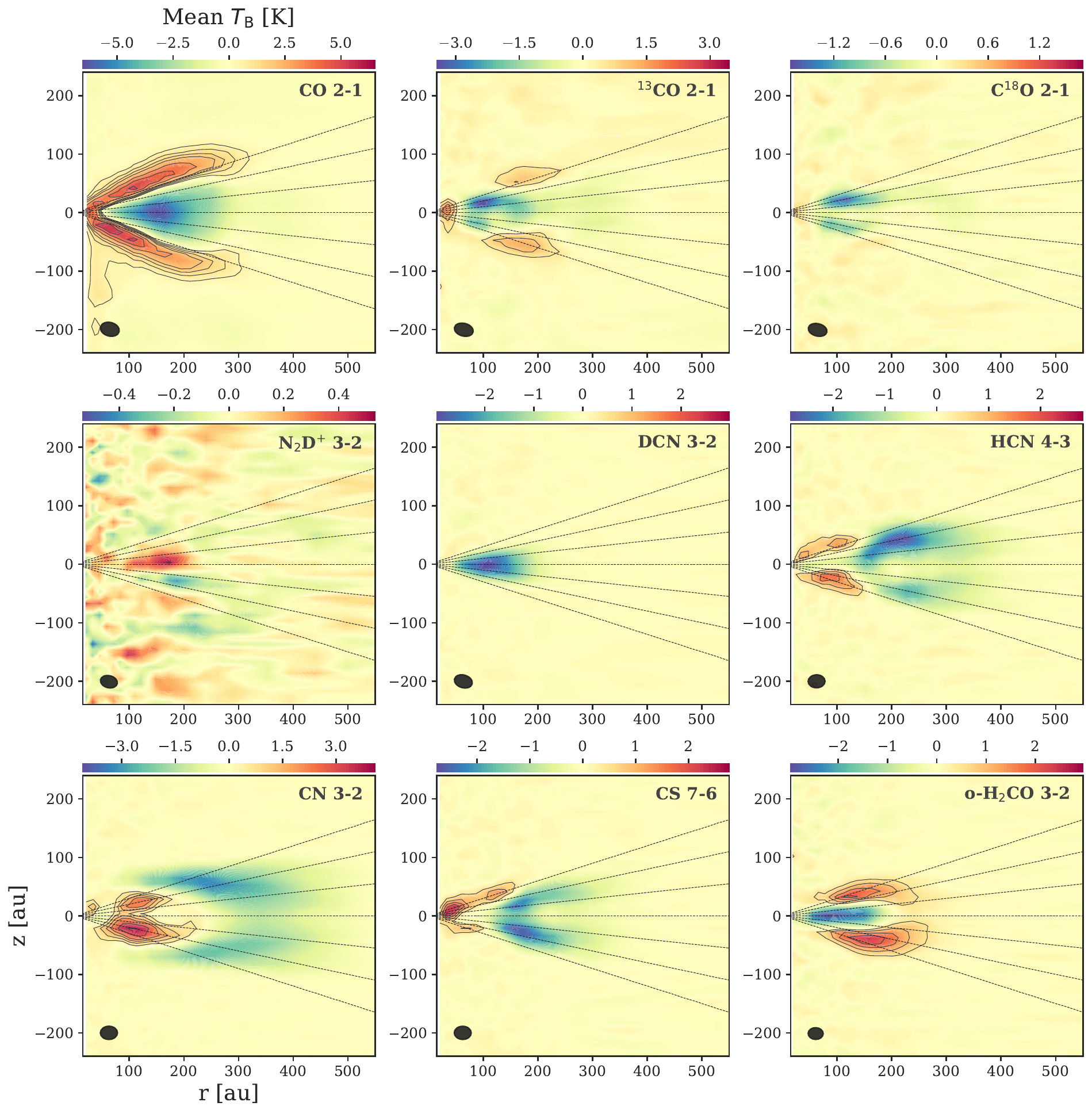}
    \caption{Tomographic residuals between the observed and modelled 
    molecular-line emission (Observation $-$ Model). Residual spectral cubes 
    are constructed by subtracting the modelled emission from the observed 
    emission in each velocity channel and are subsequently reconstructed 
    using \texttt{DRive}. The molecular transitions, dashed $z/r$ surfaces, and beam size indications
    are the same as in Figures~\ref{fig:tomo_obs} and 
    \ref{fig:tomo_model}.}
    \label{fig:tomo_res}
\end{figure*}

For a direct comparison, we apply the same tomographic reconstruction to the 
synthetic line cubes generated from our physical and chemical model, as 
described in Section~\ref{sec:tomography}. The resulting modelled tomographies 
are shown in Figure~\ref{fig:tomo_model}. We additionally construct residual 
spectral cubes by subtracting the modelled emission from the observed emission 
channel by channel and then apply the same tomographic reconstruction to these 
residual cubes. The resulting residual tomographies 
(Figure~\ref{fig:tomo_res}) reveal where, in both radius and height, the model 
reproduces or departs from the observed molecular emission.

\subsection{Constraining the Radial Chemical Structure}\label{sec:43}

\begin{figure}
    \centering
    \includegraphics[width=\linewidth]{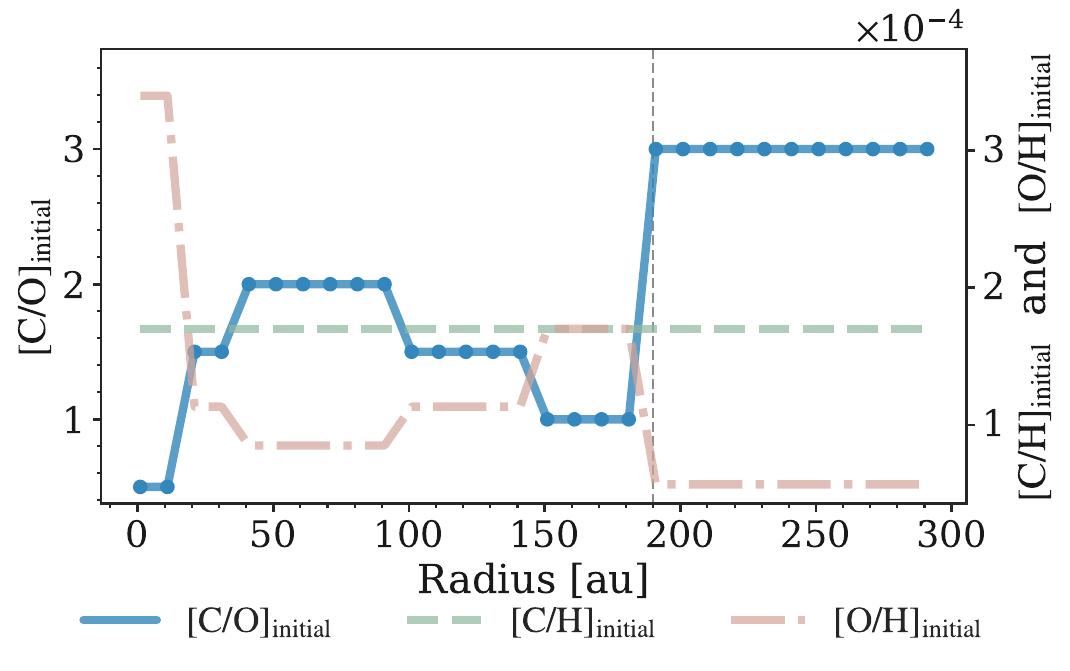}
     \caption{Radial profile of the initial elemental C/O ratio adopted in the \textsc{PEGASIS} chemical model. \purple{The profile is constructed by varying the initial atomic oxygen abundance in a dense molecular cloud model, while keeping the carbon abundance fixed, with elemental oxygen and carbon initially assigned to O (pink) and C$^+$ (green), respectively. The final abundances from these molecular cloud models, representing varying degrees of oxygen depletion, are subsequently adopted as the initial chemical conditions for the disk at each radial location (see Section~\ref{sec:disk_chemistry}).} The large-grain dust disk boundary at 190~au is indicated by a vertical grey dashed line. The adopted C/O profile is not a direct measurement of the disk elemental abundance ratio, but parameterises the radial variation in chemical conditions required to reproduce the observed molecular tomography. Within this parameterisation, the C/O ratio remains super-solar throughout the modelled disk, reflecting the reduced initial oxygen abundance favoured by the chemical modelling. \purple{Below 40~au and beyond 260~au, the sensitivity of the observations is insufficient to properly constrain the C/O ratio.}}    
    \label{fig:C_by_O_radial}
\end{figure}

\purple{Although the physical structure constrained above reproduces the overall
molecular emission morphology, a single set of initial elemental abundances
across all radii does not simultaneously reproduce the observed radial and
vertical distributions of all molecular tracers. We therefore explored radial
variations in the chemical environment, parameterised through the initial
elemental C/O ratio by varying the oxygen abundance, representing different
degrees of oxygen depletion \citep[e.g.,][]{Larsson2007, Hincelin2011}. We
first allocate the total carbon and oxygen budgets under representative dense
molecular cloud initial conditions \citep{Majumdar2017, Kashyap2024} and allow
these species to evolve. The resulting abundances are then adopted as the
initial conditions for the disk chemical evolution (see
Section~\ref{sec:disk_chemistry}). The final abundances from the dense cloud
model, with varying C/O, therefore represent varying degrees of
oxygen-depleted environments for the disk, as illustrated in
Figure~\ref{fig:C_by_O_radial}.}

\purple{\citet{Bosman2021} showed that a C/O ratio as high as 2.0 can persist in a
protoplanetary disk, even within the CO ice line. We therefore cap the C/O
grid at 2.0 for the bulk of the millimetre continuum disk ($r < 190$~au),
while in the outer disk we extend the C/O ratio up to 3.0 to test scenarios
of extreme oxygen depletion \citep[e.g.,][]{Cleeves2016}. Within 10~au, we
adopt a C/O of 0.5 to account for the presence of \ce{H2O} and \ce{CO2} in
the gas phase \citep[e.g.,][]{Romero-Mirza2024}, although our observations do
not resolve these regions. The resulting radial C/O profile that provides the
closest qualitative agreement with the observed molecular tomography is shown
in Figure~\ref{fig:C_by_O_radial}.}

\purple{This profile should not be interpreted as a direct measurement of the
elemental C/O ratio, but rather as a phenomenological representation of the
radial chemical variation favoured within our adopted disk model. We also ran
several test models: one varying the initial carbon and oxygen abundances
while keeping the C/O ratio fixed (see Section~\ref{sec:gasmass_implications}),
and one varying the initial carbon abundance at fixed oxygen abundance. Neither
set of models reproduced the observations satisfactorily. Within our current
modelling framework, the adopted initial carbon and oxygen abundances therefore
provide the best overall agreement with the observational constraints.}

\section{Discussion} \label{sec:discussion}

\purple{
This study presents the first coupled physical-astrochemical model of the Flying Saucer protoplanetary disk to investigate its outer-disk chemistry, utilising spectral energy distribution (SED), continuum, and molecular line observations in the millimetre/submillimetre range. While recent works by \citet{Dartois2026} and \citet{Ma2026} modelled the disk's physical properties from optical to submillimetre wavelengths, they focused solely on radiative transfer, excluding chemistry. We intentionally set aside shorter wavelengths to avoid additional complications such as wavelength-dependent foreground extinction and spatially varying dust compositions, factors that add complexity without meaningfully altering millimetre observables or outer-disk gas abundances \citep{Ballering2021}. Gas-phase chemistry is primarily governed by thermal structure. We defined the gas temperature structure parametrically in our model guided by molecular line observations and derived the dust temperature from continuum radiative transfer. The strong agreement between our model and the observed continuum images (Figure \ref{fig:cont_comparison}) suggests that our dust thermal structure is reasonable.}

\subsection{A Tomographically Constrained Disk Model}
The observation-guided modelling described in 
Section~\ref{sec:finding_best_model} yields the disk structure presented in Table~\ref{tab:physical_model}. Given the inherent parameter degeneracies and the assumptions of our parametric framework, this solution is not unique, but represents a physically and chemically consistent model that simultaneously satisfies the continuum, SED, and molecular-line constraints explored here.
A comparison of the observed, modelled, and residual tomographies (Figures~\ref{fig:tomo_obs}--\ref{fig:tomo_res}) shows that the model 
successfully reproduces the overall radial and vertical emission distributions of all targeted molecules except CO and \ce{o-H2CO}, despite modest discrepancies in the absolute line intensities. These differences provide useful diagnostics of where the adopted physical and chemical prescriptions remain incomplete.

\paragraph{Dust Settling}
The continuum emission and SED favour a strongly settled dust distribution. 
In our adopted model, only 0.25\% of the total dust mass resides in small 
grains ($a_{\max}=1~\mu\mathrm{m}$) that remain dynamically coupled to the 
gas, while the remaining 99.75\% resides in the settled large-grain 
population ($a_{\max}=1~\mathrm{mm}$), whose surface density declines sharply 
at $\sim190$~au. The substantially smaller scale height of the large-grain 
population demonstrates strong vertical settling, while its sharp radial 
truncation indicates that dust evolution has produced both vertical and 
radial segregation of the millimetre-sized solids.

\paragraph{Gas-to-Dust Mass Ratio}
Our adopted model favours a gas-to-dust mass ratio ( $\gamma_{gd}$) of $\sim15$, 
substantially below the canonical ISM value of 100. This relatively low ratio is required to simultaneously reproduce the CO isotopologue emission and the tomographic distributions of the molecular tracers within our adopted physical and chemical framework. Models with a canonical  $\gamma_{gd}$ ratio of 100 overproduce the C$^{18}$O emission by several times and cannot simultaneously reproduce the observed radial distributions of N$_2$D$^+$ and DCN, providing additional chemical support for a lower gas mass. \purple{We note that dust and gas mass measurements and the inferred  $\gamma_{gd}$ remain model-dependent as discussed in Section \ref{sec:gasmass_implications}.}

\paragraph{CO Emission}

The modelled CO emission arises at lower apparent altitudes than inferred 
from the observed tomography. This discrepancy should be interpreted with 
caution because the Flying Saucer is projected against bright CO emission 
from the surrounding $\rho$ Ophiuchi cloud. As noted by 
\citet{Guilloteau2016} and EODS I, foreground and background cloud 
contamination, together with interferometric filtering, can substantially 
distort the reconstructed CO emission morphology. The discrepancy in the 
vertical extent of CO may therefore reflect observational and radiative-transfer 
effects rather than uncertainty in the chemical model alone. The corresponding 
$^{13}$CO ($J=2$--1) and C$^{18}$O ($J=2$--1) tomographies provide 
additional constraints on the CO distribution and are broadly reproduced by 
the model when their abundances are obtained by scaling the modelled CO 
abundance using standard ISM isotopic ratios. 


Our reaction analysis further reveals that the processes regulating gas-phase 
CO vary with both radius and height. In the photon-dominated region (PDR) 
above the molecular layer, CO is maintained primarily through ion-mediated 
chemistry, with $\mathrm{C^+ + OH \rightarrow CO^+ + H}$ followed by 
$\mathrm{H + CO^+ \rightarrow CO + H^+}$ providing an important recycling 
pathway. Photodissociation is the dominant destruction mechanism in this 
region, directly coupling the CO abundance to UV penetration and the local 
ionisation balance that regulates the abundance of C$^+$. At larger radii and 
intermediate heights, alternative CO formation pathways become increasingly 
important, including the dissociative recombination of HCO$^+$ and 
neutral--neutral reactions involving atomic oxygen and carbon-bearing 
radicals, particularly $\mathrm{O + C_2 \rightarrow CO + C}$. This change 
in the dominant CO chemistry occurs near and beyond the large-grain dust edge, 
where the reduced dust opacity allows deeper UV penetration and the lower gas 
density modifies the local ionisation balance and radical abundances. Near 
the midplane ($z/r<0.1$), the chemistry enters a different regime, with 
gas-phase CO strongly depleted through freeze-out onto grain surfaces. The 
resulting radial and vertical variation in CO chemistry therefore reflects 
the coupled influence of temperature, UV irradiation, density, and dust 
evolution across the disk.

\paragraph{\ce{H2CO} Emission}

The model also shows a notable discrepancy in the vertical distribution of 
\ce{H2CO}. The observed tomography places the \ce{H2CO} emission in 
approximately the same molecular layer as the CO isotopologues 
($z/r\sim0.2$), whereas the model predicts emission concentrated 
predominantly toward the cold midplane. \purple{The observed emission heights are consistent with previous studies \citep[e.g.,][]{Loomis2015, Oberg2017}. However, their \ce{H2CO} distribution is centrally peaked with broad radial profiles, whereas our distribution peaks around 150-190 au. Previous modelling efforts suggest that warm gas-phase chemistry drives \ce{H2CO} production at the central peak, while cold grain-surface pathways dominate in the outer disk \citep[e.g.,][]{Willacy2009, Walsh2014}. However, as recently shown by \citet{Hernandez2024}, gas-phase production pathways can have a significant contribution even in the outer disk.} 

Our reaction analysis also identifies two competing formation pathways that operate in these distinct disk environments. In the warmer molecular layer and above ($z/r\gtrsim0.2$), gas-phase \ce{H2CO} forms primarily through \ce{O + CH3 -> H + H2CO}. In the colder disk regions, \ce{H2CO} is instead produced on grain surfaces through the successive hydrogenation of adsorbed CO, \ce{s-CO ->[s-H] s-HCO ->[s-H] s-H2CO}, followed by chemical desorption into the gas phase. The vertical location of the \ce{H2CO} emission is therefore sensitive to the relative efficiencies of its gas-phase and grain-surface formation pathways.

In our model, grain-surface formation dominates, resulting in \ce{H2CO} 
emission concentrated close to the midplane. The observed emission at 
$z/r\sim0.2$ instead suggests that warm gas-phase chemistry contributes more strongly to \ce{H2CO} production in the Flying Saucer than predicted by the current chemical model. One possible source of this discrepancy is the adopted activation barrier for the initial hydrogenation of surface CO, \ce{s-CO ->[s-H] s-HCO}, which controls the subsequent grain-surface 
production of \ce{H2CO}. If the effective barrier under disk conditions is 
higher than that adopted in our chemical network \citep{KIDA2014}, the model would overestimate the efficiency of grain-surface \ce{H2CO} formation and consequently shift the predicted emission toward the midplane. The vertical \ce{H2CO} tomography therefore provides a direct observational constraint on the competition between gas-phase and grain-surface formation pathways that would be difficult to obtain from spatially integrated line emission alone.

\subsection{Deuterium Chemistry and Vertical Stratification} \label{sec:deuteration_disk}
The two deuterated tracers considered here, \ce{N2D+} and \ce{DCN}, probe 
distinct regions of the disk. Owing to the relatively low signal-to-noise 
ratio of the \ce{N2D+} ($J=3$--2) emission, its vertical extent cannot be 
constrained precisely; the observed tomography (Figure~\ref{fig:tomo_obs}) suggests emission extending from the midplane to approximately $z/r\sim0.2$. \purple{The tomography (Figure \ref{fig:tomo_obs}) clearly reveals that \ce{N2D+} always arises from CO-depleted regions, which is consistent with other studies \citep[e.g.,][]{Qi2015, Salinas2017}.} In contrast, the \ce{DCN} ($J=3$--2) emission is clearly concentrated close to the disk midplane. The model reproduces this overall stratification: \ce{N2D+} peaks near $z/r\sim0.15$ with a radial maximum at $\sim200$~au, whereas DCN peaks close to the midplane at 
$\sim100$~au (Figure~\ref{fig:tomo_model}). The agreement between the 
observed and modelled distributions indicates that the two species trace 
different regimes of low-temperature deuterium chemistry.

Our reaction analysis shows that \ce{N2D+} formation in the emitting regions 
is controlled primarily by two pathways:
\ce{N2 + H2D+ -> N2D+ + H2} (Ch-I) and
\ce{N2H+ + D -> N2D+ + H} (Ch-II). The relative contribution of these 
channels varies with the local physical and chemical conditions. The 
\ce{H2D+} required for Ch-I is produced through the fundamental 
fractionation reaction
\ce{H3+ + HD <=> H2D+ + H2 + 230 K}. Because the reverse reaction is 
endothermic, it becomes inefficient at low temperatures, allowing \ce{H2D+} 
to become enhanced in the coldest disk regions. Ch-I therefore dominates 
\ce{N2D+} production in cold, CO-depleted gas. Ch-II becomes increasingly 
important in cold but more strongly irradiated regions, where \ce{N2H+} 
remains abundant and photodissociation of HD increases the availability of 
atomic D. \ce{N2D+} is readily destroyed by CO. Near the outer edge of the large-grain dust disk, reduced dust opacity permits deeper UV penetration while the temperature remains sufficiently low for \ce{H2D+}-driven chemistry to remain efficient. Both channels can therefore contribute to \ce{N2D+} production in this region, providing a chemical explanation for the enhanced outer \ce{N2D+} emission seen in both the model and the observed tomography. \purple{While most studies identify Ch-I as the primary formation pathway for \ce{N2D+} in cold, CO-depleted regions \citep[e.g.,][]{Salinas2017, Cataldi2021}, Ch-II is generally found to significantly contribute above the CO snow surface \citep{Aikawa2018}. Our model demonstrates that under strong irradiation, Ch-II can become the dominant pathway even beneath the CO snow surface.}

DCN follows a different reaction sequence. In the emitting regions of the 
model, it is formed predominantly through the dissociative recombination
\[
\ce{DCNH+ + e- -> H + DCN}.
\]
The precursor ion \ce{DCNH+} is produced primarily through
\begin{align*}
\ce{H2 + DCN+ &-> H + DCNH+}, \\
\ce{HCN + H2D+ &-> H2 + DCNH+}, \\
\ce{H2 + DNC+ &-> H + DCNH+}, \\
\ce{HNC + H2D+ &-> H2 + DCNH+}.
\end{align*}
\noindent
These pathways are characteristic of low-temperature chemistry close to the disk midplane, with the deuterium enrichment driven directly or indirectly by \ce{H2D+}. However, warmer channels involving deuterated hydrocarbons are usually considered as major formation pathways in protplanetary disks \citep[e.g.,][]{Millar1989, Turner2001, Salinas2017, Romero-Mirza2023}, but they contribute negligibly to DCN production under the physical conditions favoured by our model. The concentration of the observed DCN emission near the midplane is therefore consistent with a predominantly low-temperature formation pathway in the Flying Saucer.

\paragraph{Deuterium Fractionation}

\begin{figure}
    \centering
    \includegraphics[width=1.0\linewidth]{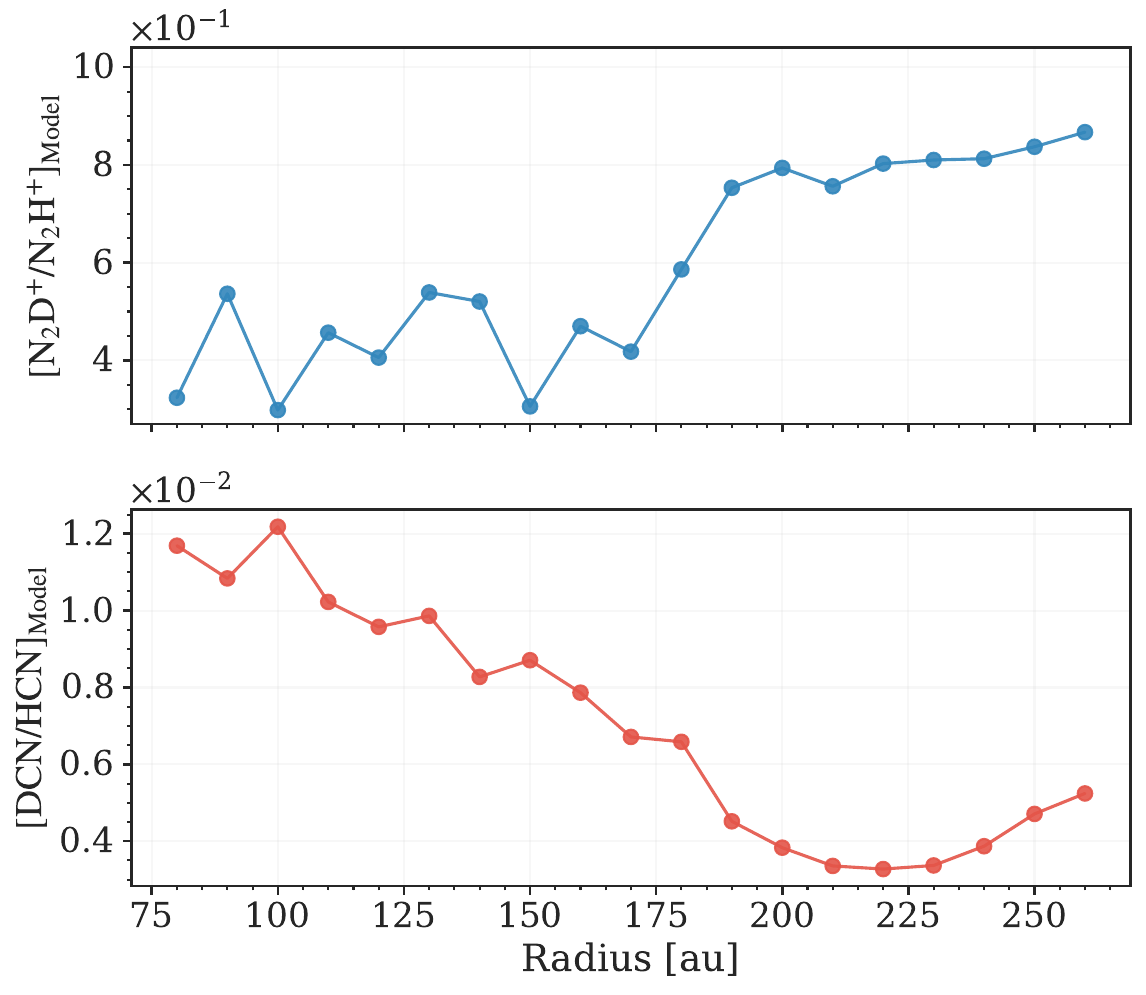}
    \caption{Radial deuterium-fractionation profiles predicted by the adopted astrochemical model for \ce{N2D+}/\ce{N2H+} and DCN/HCN. The DCN/HCN ratio should be interpreted with caution because DCN and HCN trace different vertical layers (Figure~\ref{fig:tomo_obs}).}
    \label{fig:D_by_H_ratio}
\end{figure}

We use the surface densities of \ce{N2D+}, \ce{N2H+}, \ce{DCN}, and 
\ce{HCN} predicted by the astrochemical model to examine the radial variation 
of molecular deuterium fractionation. As shown in 
Figure~\ref{fig:D_by_H_ratio}, 
$N(\mathrm{N_2D^+})/N(\mathrm{N_2H^+})$ increases from $\sim0.3$ in the 
inner emitting region to $\sim0.8$ in the outer disk. In contrast, 
$N(\mathrm{DCN})/N(\mathrm{HCN})$ decreases from $\sim0.012$ near 100~au 
to $\sim0.004$ near 200~au before increasing again beyond $\sim220$~au. 
The outward increase in $N(\mathrm{N_2D^+})/N(\mathrm{N_2H^+})$ is 
consistent with increasingly cold and CO-depleted conditions at larger 
radii, where \ce{H2D+}-mediated fractionation becomes more efficient. 
Outward enhancements of deuterium fractionation have also been reported in 
other protoplanetary disks \citep[e.g.,][]{Cataldi2021}.

The radial behaviour of $N(\mathrm{DCN})/N(\mathrm{HCN})$ requires greater 
caution. Its decrease over much of the disk contrasts with the outward 
increase reported for several other disks \citep[e.g.,][]{Cataldi2021}. More 
importantly, DCN and HCN do not trace the same physical layer in the Flying 
Saucer. The tomography shows that DCN is concentrated close to the midplane, 
whereas HCN arises predominantly from the warmer, elevated molecular layer 
(Figure~\ref{fig:tomo_obs}). A vertically integrated DCN/HCN ratio therefore 
need not represent the local deuterium fractionation when the two species 
sample different physical environments. By contrast, \ce{N2D+} and 
\ce{N2H+} are expected to trace more closely related cold, CO-depleted gas 
in our model. This demonstrates that molecular D/H proxies must be interpreted 
together with the spatial origin of the corresponding species; abundance 
ratios alone can otherwise mix chemically distinct disk layers.

Despite their different radial behaviour, the overall magnitudes of the 
predicted deuterium-fractionation ratios are comparable to those inferred in 
other protoplanetary disks. Values of 
$N(\mathrm{N_2D^+})/N(\mathrm{N_2H^+})$ can reach a few 
$\times10^{-1}$, while $N(\mathrm{DCN})/N(\mathrm{HCN})$ is typically of 
order $10^{-2}$--$10^{-1}$ (Table~\ref{tab:deuteration_ratios}). 
Table~\ref{tab:deuteration_ratios} also compares our results with those 
previously inferred for the Flying Saucer in EODS III. The differences 
primarily reflect the revised physical structure adopted here and the 
explicit astrochemical evolution of the molecular abundances, rather than 
the parametric abundance prescription employed in EODS III. This comparison 
illustrates the importance of coupling molecular abundance calculations to 
the physical disk structure when interpreting deuterium fractionation.

\begin{deluxetable*}{lccccc}
\tablecaption{$N(\mathrm{N_2D^+})/N(\mathrm{N_2H^+})$ and 
$N(\mathrm{DCN})/N(\mathrm{HCN})$ \purple{Column Density Ratios} in 
Protoplanetary Disks \label{tab:deuteration_ratios}}
\tablewidth{0pt}
\tablehead{
  \colhead{Source Name} &
  \colhead{$N(\mathrm{N_2D^+})/N(\mathrm{N_2H^+})$} & 
  \colhead{$N(\mathrm{DCN})/N(\mathrm{HCN})$} & 
  \colhead{Key References}
}

\startdata
Flying Saucer & $(3 - 8) \times 10^{-1}$ & $(1.2 - 0.4) \times 10^{-2}$ & This Study (theoretical)\\
& \nodata & $(1.22 - 0.96) \times 10^{-1}$ & EODS III\\
AS 209 & $(3 - 5) \times 10^{-1}$ & $(3 - 5) \times 10^{-2}$ & 1, 2, 3 \\
TW Hya & \nodata & $(1 - 3) \times 10^{-2}$ & 5, 6 \\
IM Lup & $(1 - 100) \times 10^{-2}$ & $(4 - 6) \times 10^{-2}$ & 2, 3 \\
GM Aur & $(1 - 80) \times 10^{-2}$ & $(1 - 80) \times 10^{-3}$ & 3 \\
V4046 Sgr & \nodata & $(5 - 6) \times 10^{-3}$ & 2 \\
MWC 480 & $< 5 \times 10^{-2}$ & $(1 - 8) \times 10^{-2}$ & 2, 3 \\
HD 163296 & $(3.4 - 4.5) \times 10^{-1}$ & $\sim 2 \times 10^{-2}$ & 3, 4 \\
LkCa 15 & \nodata & $(4 - 12) \times 10^{-2}$ & 2\\
PDS 70 & \nodata & $\sim 2 \times 10^{-2}$ & 7
\enddata
\tablecomments{For the Flying Saucer, the reported ratios correspond to the 
$100$--$200\,\mathrm{au}$ radial range. For other sources, values 
represent either radial-profile peaks or disk-averaged column-density 
measurements found across the literature and are therefore not necessarily directly equivalent. All ranges include their uncertainties as well. As 
discussed in Section~\ref{sec:deuteration_disk}, the 
$N(\mathrm{DCN})/N(\mathrm{HCN})$ ratio for the Flying Saucer should be 
interpreted with caution because the two species trace different vertical 
layers.}
\tablerefs{(1) \citet{Huang2015}; (2) \citet{Huang2017}; 
(3) \citet{Cataldi2021}; (4) \citet{Salinas2017}; 
(5) \citet{Qi2008}; (6) \citet{Oberg2012}; (7) \citet{Rampinelli2025}.}
\end{deluxetable*}

The $N(\mathrm{N_2D^+})/N(\mathrm{N_2H^+})$ ratio reaches values as high 
as $\sim0.8$, substantially exceeding 
$N(\mathrm{DCN})/N(\mathrm{HCN})$ over most of the disk. Together with the 
association of \ce{N2D+} and \ce{N2H+} with cold, CO-depleted gas, this 
suggests that \ce{N2D+}/\ce{N2H+} provides a more direct tracer of 
low-temperature deuterium fractionation in the Flying Saucer than DCN/HCN. 
More generally, the tomographic results demonstrate that molecular 
fractionation ratios cannot be interpreted independently of the radial and 
vertical regions from which the corresponding emission originates.

\subsection{C/O ratio within 200 au}

Chemical evolution in the molecular cloud and subsequently in the disk
redistributes the initial elemental inventory between the gas and grain-surface
ices. In the denser, cooler parts of the disk, much of the carbon is stored in
hydrocarbon and other carbon-bearing ices, while water ice is a major reservoir
of oxygen. At the heights probed by our observations ($0.1 < z/r < 0.3$),
\ce{CO} is a major gas-phase carrier of both elements.

\purple{To best represent the observed \ce{CO} content, our model requires an
initial elemental C/O ratio dropping from 2.0 to 1.0 between 50--180~au
(Sect.~\ref{sec:43} and Fig.~\ref{fig:C_by_O_radial}). Between 50 and
140~au, the gas-phase C/O in the molecular layer exceeds unity because carbon
outside \ce{CO} outweighs oxygen outside \ce{CO}. Photodissociation of
\ce{CO} supplies atomic \ce{C}, which can then be photoionised to form
\ce{C^+}. Previous studies have demonstrated that an elevated C/O ratio (as
high as $\sim$2.0) is possible within CO snow surfaces driven by strong UV
irradiation and small-grain depletion \citep{Bergin2016, Bosman2021,
Calahan2023}. Consistent with this, our model features strong UV irradiation
and low small-grain densities in this region (see $\rho_{\rm sg}$ and
$F_{\rm UV}$, Figure~\ref{fig:phy_struc}). Farther out, the layer cools and
the UV field weakens, changing how carbon and oxygen are distributed between
gas and ice. By 150--180~au, atomic oxygen nearly balances the carbon outside
\ce{CO}. A C/O ratio near unity may still be needed to explain abundances when substantial amounts of both elements reside outside CO. Many studies support this C/O~$\sim$~1 scenario, where \ce{CO} remains the only major contributor of gas-phase C and O in the outer disk while hydrocarbons and water remain sequestered on midplane grains \citep[e.g.,][]{Kashyap2024, Kashyap2026}.}

\subsection{A Chemically Distinct Outer Disk Beyond the Millimetre Dust Edge}

The molecular tomography reveals a distinct double-peaked radial morphology in
\ce{N2D+}, DCN, and several other tracers, with emission peaking near
$\sim$100~au and rising again at and beyond the large-grain dust edge at
$\sim$190~au. This outer molecular component closely coincides with the sharp
decline in the large-grain surface density (Equation~\ref{eq:sedn_lg}), while
the gas disk extends to substantially larger radii. For the deuterated species,
this morphology is particularly significant because \ce{N2D+} and DCN
preferentially trace cold material close to the disk midplane
(Figure~\ref{fig:tomo_obs}; Section~\ref{sec:deuteration_disk}). Their renewed
emission beyond the main dust disk therefore points to a second region where
low-temperature chemistry becomes efficient.

\purple{The outer \ce{N2D+} enhancement (Figure~\ref{fig:tomo_obs}) implies
strong CO depletion, since gas-phase CO is an efficient destroyer of \ce{N2D+}.
We reproduce this in our model by adopting an elevated C/O ratio of 3.0 beyond 200~au (see Section~\ref{sec:43} and Figure~\ref{fig:C_by_O_radial}). This contradicts previous studies that attribute a secondary CO desorption front to a strong change in dust surface density \citep[e.g.,][]{Cleeves2016, Huang2017, Kashyap2024}. We interpret this CO depletion, coupled with the abrupt truncation of the (sub-)mm continuum disk \citep{Guilloteau2025, Dartois2026, Ma2026}, as evidence of dust dynamics: CO froze onto large grains that subsequently drifted inward in the past. This highlights the critical need to couple dust transport with astrochemical modelling \citep[e.g.,][]{Piso2015, Booth2019, Marel2021}, which is beyond the scope of the present work.}

The strong \ce{N2D+} and DCN emission near the millimetre dust edge also points
to efficient deuterium fractionation. As discussed in
Section~\ref{sec:deuteration_disk}, \ce{H2D+} is a key precursor to cold
deuterium chemistry, and its abundance is favoured at low temperatures when CO
is depleted. The sharp reduction in large-grain surface density may additionally
allow stellar radiation and cosmic rays to penetrate more deeply into the outer
disk, increasing the local ionisation fraction. The combined effects of low
temperature, CO depletion, and enhanced ionisation therefore create favourable
conditions for efficient deuteration and can naturally account for the increased
production of \ce{N2D+} and DCN.

\purple{Enhancements of deuterated molecular emission immediately outside
millimetre dust continuum edges have been identified in several other
protoplanetary disks \citep[e.g.,][]{Huang2017, Carney2018, Law2021,
Kashyap2024} and are typically associated with abrupt changes in the local
physical and chemical environment \citep[e.g.,][]{Cleeves2016, Kashyap2024}.
The Flying Saucer provides a complementary case in which the edge-on geometry
allows this transition to be resolved in both radius and height. These results
therefore suggest that a sharp millimetre-scale dust edge marks a distinct
shift in volatile chemistry, producing an outer reservoir with enhanced
deuterium fractionation, higher ionisation, and CO depletion.}

\subsection{Chemistry of the Elevated Molecular Layer}
HCN, CN, and CS provide complementary probes of the elevated molecular layer.
The observed tomography places all three species predominantly near
$z/r \sim 0.2$, where their chemistry is regulated by the interplay between
molecular formation and UV-driven processing. Their common emitting layer
therefore provides an independent test of the vertical radiation and chemical
structure adopted in our model.

\paragraph{CN and HCN}
Our reaction analysis shows that HCN is produced through several competing
neutral--neutral and ion--neutral pathways,
\begin{align*}
\ce{H + C2N   -> C  + HCN},  \\
\ce{C + HNC   -> C  + HCN},  \\
\ce{HCNH+ + e- -> H + HCN},  \\
\ce{H2 + HC3N+ -> HCN + C2H2+},
\end{align*}
\noindent
with their relative contributions varying with radius. \purple{These pathways
share some similarities with those identified in previous protoplanetary disk
chemical models. For example, \citet{Semenov2011} found that the principal
gas-phase formation routes of HCN and HNC include the neutral--neutral reaction
\ce{N + CH2 -> HCN + H} and the dissociative recombination of \ce{HCNH+}.
They also identified \ce{C + HNC -> C + HCN} as an important route for
converting HNC into HCN. \citet{Walsh2015} similarly highlighted the role of
ion--molecule chemistry, in which reactions involving \ce{CN+}, \ce{HCN+}, and
\ce{HCNH+} ultimately contribute to HCN production through dissociative
recombination. Thus, the importance of the \ce{HCNH+} recombination and
\ce{C + HNC} channels in our model is consistent with established gas-phase HCN
chemistry, although the relative importance of individual pathways depends on
the local physical and chemical conditions. Other disk models also identify
\ce{CN + H2 -> HCN + H} as a possible formation route; however, this reaction
has an activation barrier and is expected to be most relevant in sufficiently
warm gas \citep{Walsh2015, Visser2018}.}

Gas-phase HCN is destroyed primarily through two channels: \ce{C2 + HCN -> H +
C3N} and \ce{HCN + Photon -> H + CN}. At larger $z/r$, photodissociation
becomes more dominant than the channel involving local carbon-chain chemistry.
\purple{This is consistent with the general picture from disk models, in which
HCN photodissociation becomes increasingly important in the irradiated upper
layers \citep{Semenov2011, Walsh2015}. The concentration of HCN near
$z/r \sim 0.2$ therefore reflects the chemical conditions of the molecular
layer rather than the colder midplane chemistry traced by species such as DCN.}

\purple{CN traces a closely related but more strongly UV-processed environment.
In our chemical network, CN production within the molecular layer is dominated
by the photodissociation of carbon-chain nitriles, such as
\ce{HC3N + Photon -> CN + C2H} and \ce{HCN + Photon -> CN + H}. The latter
reaction directly couples the destruction of HCN to the production of CN.
Previous disk models also identify HCN and HNC photodissociation as important
sources of CN, but emphasise that CN can additionally form through rapid
neutral--neutral reactions involving atomic nitrogen, including
\ce{N + C2 -> C + CN} and \ce{N + CH -> H + CN} \citep{Semenov2011,
Walsh2015}. \citet{Visser2018} further discuss a pathway initiated by
\ce{N + H2^* -> NH + H}, in which vibrationally excited molecular hydrogen
enables nitrogen chemistry that subsequently contributes to CN and related
nitrile formation.} At greater heights in our model, the dominant CN formation
pathways similarly shift towards neutral--neutral reactions involving atomic
nitrogen, principally \ce{N + C2 -> C + CN} and \ce{N + CH -> H + CN}, with a
smaller contribution from the dissociative recombination of \ce{HCNH+}. This
vertical change in the dominant reaction pathways is consistent with CN tracing
the UV-irradiated transition between the molecular layer and the PDR. Although
the model reproduces the observed vertical location of the CN emission, it
systematically underpredicts its intensity. This discrepancy may indicate
uncertainties in the adopted CN chemistry.

\paragraph{CS}
CS provides an additional probe of the irradiated molecular layer. In our
model, it is formed predominantly through a combination of neutral--neutral
reactions and dissociative recombination of sulfur-bearing ions:
\begin{align*}
\ce{S  + C2   -> C + CS}, \\
\ce{HCS+ + e- -> H + CS}, \\
\ce{C2S+ + e- -> C + CS},
\end{align*}
while photodissociation, \ce{CS + Photon -> C + S}, provides the principal
destruction pathway. The contribution of both neutral and ion-mediated formation
routes is consistent with previous disk chemical models. \purple{\citet{Semenov2018}
identified dissociative recombination of sulfur-bearing ions, including
\ce{HCS+}, \ce{C2S+}, and \ce{C3S+}, alongside neutral--neutral reactions of
atomic sulfur with small hydrocarbons such as \ce{CH}, \ce{CH2}, and \ce{C2},
as important CS formation pathways. Similarly, \citet{LeGal2019} discussed two
complementary routes involving reactions of \ce{S+} with small hydrocarbons
followed by dissociative recombination, and neutral--neutral reactions between
atomic sulfur and hydrocarbons in deeper disk layers. The relative importance
of these formation routes may also vary with disk radius and irradiation
conditions. \citet{Kashyap2026}, in their chemical modelling of HD~163296,
found that ion-mediated pathways, including \ce{HOCS+ + e- -> CS + OH} and
\ce{H + HCS -> CS + H2}, contribute to CS production in the inner disk,
whereas \ce{S + C2 -> C + CS} dominates in the outer disk. This outer-disk
pathway is consistent with the dominant neutral--neutral formation channel in
our model. Complementary observational evidence for a role of ionisation comes
from \citet{Law2026}, who reported a positive correlation between stellar X-ray
luminosity and CS column density across a sample of protoplanetary disks. They
interpreted this correlation as evidence that X-ray-enhanced abundances of
\ce{S+} and \ce{C+} promote ion--neutral CS formation in the upper disk
layers.}

In our model, the contributions from \ce{S + C2} and the dissociative
recombination of \ce{HCS+} and \ce{C2S+} indicate that both neutral sulfur
chemistry and sulfur-bearing ion chemistry are important in the emitting region.
The competition between these formation pathways and photodissociation therefore
makes the CS abundance sensitive to the local radiation and chemical
environment. The model reproduces the observed CS ($J = 3$--$2$) emitting layer
over most of the disk, with the principal discrepancy confined to the
innermost $\sim$50~au.

Taken together, the HCN, CN, and CS tomographies show that the adopted model
broadly captures the location of the UV-irradiated molecular layer, while the
remaining CN intensity discrepancy identifies a specific limitation in the
underlying chemical network.

\subsection{\purple{CO-based Gas Mass, Elemental Depletion,
and the Path Towards Better Constraints}}
\label{sec:gasmass_implications}

\paragraph{Gas-to-Dust ratio}

\purple{For the adopted Flying Saucer model, we infer a gas mass of \(M_{\mathrm{gas}}\simeq1.8\times10^{-3}\,M_\odot\) and a dust mass of \(M_{\mathrm{dust}}\simeq1.2\times10^{-4}\,M_\odot\), with first-order flux-based uncertainties of approximately 28\% and 10\%, respectively
(see Appendix \ref{app:flux}).}

\purple{Therefore, if the Flying Saucer inherited a  $\gamma_{gd}$ ratio near 100, its present disk-averaged value of $\sim15$ would imply that the disk has lost a larger fraction of its initial gas reservoir than of its dust. One possible mechanism is photoevaporation of the disk surface \citep{Williams2014}. In our model, most of the dust mass resides in large grains settled near the midplane, where they are less readily carried away by a photoevaporative wind \citep{Hutchison2016}. Settling could therefore help the disk retain solids as gas is lost, although the relative contributions of stellar accretion and winds remain uncertain.}

\purple{Comparable ratios have been reported for other Class~II disks. For DO~Tau, \citet{Williams2014} inferred a gas-to-dust mass ratio of 14 from CO isotopologue and continuum observations. The gas and dust masses in the MAPS model of AS~209 \citep{Oberg2021, Zhang2021} likewise imply a ratio of $\sim9$. Across the ALMA Survey of Gas Evolution of PROtoplanetary Disks (AGE-PRO) Lupus sample \citep{Zhang2025,Deng2025}, joint modelling of CO isotopologues and \ce{N2H+} yielded ratios ranging from $\sim13$ to $\sim140$, with a median of $\sim40$ \citep{Trapman2025}. The Flying Saucer thus lies at the lower end of the range inferred for this sample, suggesting substantial evolution from the canonical ISM gas-to-dust ratio.}

\paragraph{Related uncertainties}
\purple{The flux-based uncertainties are much smaller than the systematic uncertainties introduced by the modelling assumptions, which can amount to factors of \(\sim2\)--3 in the gas mass \citep{Zhang2021} and \(\sim2\) in the dust mass \citep{AndrewsWilliams2005}.}

\purple{The dominant uncertainty in the dust mass arises from the assumed millimetre dust absorption opacity, \(\kappa_{\rm abs}\). Our dust opacity values are consistent with standard assumptions in the literature and align with EODS I and \citet{Gavino2021}.}

\purple{For the common practice of direct derivation of the gas mass from CO isotopologue observations, the main sources of uncertainty are the adopted isotopologue abundance ratios, \([\mathrm{CO}]/[{}^{13}\mathrm{CO}]=70\) and \([\mathrm{CO}]/[\mathrm{C}^{18}\mathrm{O}]=560\) \citep{Nomura23}, together with the assumed CO-to-H\(_2\) conversion factor \citep{Mootello17}.}

\purple{On our side, we do not rely on any assumed CO-to-H$_2$ ratio since we solve the chemistry. The gas mass derived from our model is adjusted to account for the observed line intensities. In this respect, the most stringent constraints come from the CO isotopologue transitions.}

\purple{Our chemical network, however, does not explicitly include carbon-isotope chemistry, and the $^{13}$CO and C$^{18}$O abundances are therefore derived by scaling the modelled CO abundance using fixed ISM isotopic ratios. The inferred gas mass also depends on the adopted thermal structure, elemental abundances, and CO chemistry. Hence, although our observations favour a low gas-to-dust mass ratio within the adopted framework, its precise value and physical origin remain uncertain.}

\paragraph{A new Approach}
\purple{In our model, CO emission alone
cannot distinguish between low elemental abundances and low gas mass.
To illustrate this, we compare three \texttt{PEGASIS} models
(see Appendix \ref{app:gasmass} for details): a reference
model with $[\mathrm{C/H}]_{0} = 1.70 \times 10^{-4}$ and
$[\mathrm{O/H}]_{0} = 8.50 \times 10^{-5}$ (C/O $= 2.0$);
a C/O-depleted model in which both C and O are halved at fixed C/O;
and a C/O-depleted model with twice the gas mass. As shown in Figure~\ref{fig:col_density_ratios}, halving C and O reduces the CO column by a factor of two, while doubling the gas mass in the depleted model approximately restores it. The two scenarios are therefore almost indistinguishable from CO
observations alone.}
\purple{Multi-species observations break this degeneracy: CS is relatively insensitive to the elemental C and O budget, while both CO and CS respond nearly linearly to gas mass, making them particularly promising complementary mass tracers. In contrast, \ce{N2H+} and \ce{N2D+} are enhanced by both elemental depletion and increasing gas mass, while probing colder, CO-depleted regions of the disk. HCN and DCN show similar enhancements, whereas CN and \ce{H2CO} provide additional constraints through their distinct radial responses to elemental depletion. These contrasting chemical responses, together with the ability of different species to probe distinct vertical layers, highlight the potential of spatially resolved multi-molecular observations to break the degeneracy between gas mass and elemental abundances. Future multi-line ALMA observations targeting these species would represent a powerful next step for edge-on disks, where the vertical location is constrained.}



\section{Summary}
\label{sec:summary}

We have constructed an integrated physical and astrochemical model of the nearly edge-on Flying Saucer protoplanetary disk by combining ALMA dust continuum observations, molecular-line tomography, and the three-phase gas--grain astrochemical model \texttt{PEGASIS}. Unlike comparisons based solely on spatially integrated line emission, the tomographic reconstruction constrains where the molecular emission originates in both radius and height, allowing the physical structure and chemistry of the disk model to be tested simultaneously. Our principal results are as follows.

\begin{enumerate}


\item \purple{The continuum emission at 231 and 341~GHz and the corresponding SED over the same wavelength range favour a strongly settled, two-population dust distribution. In our adopted model, approximately 99.75\% of the dust mass resides in the large-grain component, which is sharply truncated at $\sim190$~au, while the total dust mass is $1.2\times10^{-4}\,M_{\odot}$, with a first-order flux-based uncertainty of $\sim10\%$. Reproducing the less contaminated $^{13}$CO and C$^{18}$O emission requires a gas mass of $1.8\times10^{-3}\,M_{\odot}$ within our adopted physical and chemical framework, with a corresponding flux-based uncertainty of $\sim28\%$. This yields a gas-to-dust mass ratio of $\sim15$, with a propagated flux-based uncertainty of $< 30\%$, substantially below the canonical ISM value. The larger systematic uncertainties associated with the modelling assumptions should, however, be kept in mind when interpreting this ratio.}

\item The adopted model reproduces the overall radial and vertical emission 
morphology of most of the molecular tracers, revealing pronounced chemical 
stratification. DCN is concentrated close to the cold midplane, \ce{N2D+} 
traces cold, CO-depleted material at larger radii and somewhat greater 
heights, while HCN, CN, and CS predominantly arise from the elevated 
molecular layer near $z/r\sim0.2$. The principal morphological discrepancies 
occur for CO and \ce{o-H2CO}. The CO comparison is complicated by emission 
from the surrounding $\rho$ Ophiuchi cloud and interferometric filtering, 
whereas the overly midplane-confined model \ce{H2CO} emission indicates that 
the balance between cold grain-surface and warm gas-phase formation is not 
fully reproduced by the adopted chemical network.

\item The molecular tomography provides complementary constraints on the gas 
temperature structure that are not available from optically thick CO alone. 
Reproducing the distributions of \ce{N2D+}, DCN, and the CO isotopologues 
favours a warmer inner midplane within $\sim80$~au and a steeper decline in 
the atmospheric temperature beyond $\sim200$~au than obtained by extrapolating 
the global temperature prescription constrained primarily over intermediate 
disk radii. This indicates that a single global radial temperature 
parameterisation does not adequately describe all regions of the disk and 
demonstrates the sensitivity of spatially resolved chemistry to the underlying 
thermal structure.

\item The spatially resolved chemistry demonstrates that molecular 
fractionation ratios cannot be interpreted independently of the regions from 
which the corresponding species originate. The model predicts 
$N(\mathrm{N_2D^+})/N(\mathrm{N_2H^+})$ increasing from $\sim0.3$ to 
$\sim0.8$ toward larger radii, consistent with increasingly cold and 
CO-depleted conditions. In contrast, DCN and HCN trace different vertical 
layers, so their vertically integrated abundance ratio need not represent the 
local deuterium fractionation. In the Flying Saucer, 
\ce{N2D+}/\ce{N2H+} therefore provides a more direct tracer of 
low-temperature deuterium fractionation than DCN/HCN. More generally, 
molecular abundance ratios must be interpreted together with the radial and 
vertical origin of the species involved.


\item \purple{Most notably, the molecular tomography reveals a chemically distinct outer disk associated with the sharp truncation of the large-grain population. \ce{N2D+} and DCN show a double-peaked radial morphology, with a second emission component emerging near and beyond the millimetre dust edge ($\sim190$~au), consistent with enhanced low-temperature chemistry and deuterium fractionation under strong CO depletion. Reproducing this outer component requires a radial change in the chemical environment, parametrised in our model through a radially varying initial elemental C/O ratio. The inferred CO depletion suggests that CO frozen onto large grains may have been transported inwards through radial drift. Beyond the dust edge, the sharp decline in large-grain surface density may further alter UV penetration and grain-surface reactions, modifying the balance between gas-phase and grain-surface chemistry. The continuum edge may therefore mark not only a transition in the distribution of solids but also a chemical boundary shaped by the coupled evolution of dust and volatiles.}


\item \purple{CO emission alone cannot distinguish between low elemental C and O abundances and low total gas mass: our \texttt{PEGASIS} models show that halving C and O reduces the CO column by approximately a factor of two, whereas doubling the gas mass at the depleted composition largely restores it. Multi-molecular observations offer a means of breaking this degeneracy. Both CO and CS respond nearly linearly to gas mass, but CS is relatively insensitive to elemental depletion. In contrast, \ce{N2H+}, \ce{N2D+}, HCN and DCN are enhanced by both elemental depletion and increasing gas mass, with \ce{N2H+} and \ce{N2D+} additionally probing cold, CO-depleted regions. CN shows a radially dependent response, while \ce{H2CO} is suppressed by elemental depletion. Multi-line ALMA observations targeting these complementary tracers could therefore provide tighter constraints on both the elemental composition and the total gas mass of disks.}

\end{enumerate}

These results establish edge-on molecular tomography as a stringent 
two-dimensional test of protoplanetary disk chemistry, enabling models to be 
evaluated not only by the amount of molecular emission they produce, but also 
by its radial and vertical distribution. In the Flying Saucer, this approach 
reveals how dust settling, thermal structure, and the outer millimeter dust 
edge shape molecular stratification, deuterium chemistry, and CO freeze-out. 
Applying such tomography to a larger sample of edge-on disks will provide a 
powerful means of investigating how dust evolution and disk structure shape 
the gas and ice reservoirs available for planet formation.
\section*{Acknowledgments}
\purple{We thank the anonymous referee for insightful comments and constructive suggestions that have significantly improved
the scientific rigor, clarity, and overall quality of this manuscript.} This paper makes use of the following ALMA data: ADS/JAO ALMA$\#$2023.1.00907.S. ALMA is a partnership of ESO (representing its member states), NSF (USA) and NINS (Japan), together with NRC (Canada), MOST and ASIAA (Taiwan), and KASI (Republic of Korea), in cooperation with the Republic of Chile. The Joint ALMA Observatory is operated by ESO, AUI/NRAO and NAOJ. The National Radio Astronomy Observatory is a facility of the National Science Foundation operated under a cooperative agreement by Associated Universities, Inc. L.M. acknowledges funding support from the DAE through the NISER project RNI 4011. This research was carried out in part at the Jet Propulsion Laboratory, which is operated for NASA by the California Institute of Technology. A.D. and S.G. thank the French CNRS programs PNP, PNPS, and PCMI. The Open Access Fees for this article was fully funded by the One Nation One Subscription (ONOS) Initiative of Govt. of India (https://ror.org/036h6g940).  
\facility{ALMA}   

\software{\texttt{PEGASIS} \citep{Maitrey2025, Kashyap2026}, \texttt{DRive} \citep{Kashyap2026}, \href{https://imager.oasu.u-bordeaux.fr/imager}{\texttt{Imager}} \citep{Guilloteau2025} \texttt{RADMC 3D} \citep{RAMC3D}, \texttt{OpTool} \citep{Dominik2021}, \texttt{numpy} \citep{numpy}, astropy \citep{astropy:2013, astropy:2018, astropy:2022}, \texttt{matplotlib} \citep{matplotlib}}

\bibliography{main}{}
\bibliographystyle{aasjournal}

\appendix
\twocolumngrid


\section{Temperature Structure Comparison}
\counterwithin{figure}{section}
\setcounter{figure}{0}
\purple{A comparison between the gas temperature structure from \citet{Guilloteau2025} and this study is presented in Figure \ref{fig:temp_comp_eodsI_vs_kashayp}.}
\begin{figure*}
    \centering
    \includegraphics[width=0.8\linewidth]{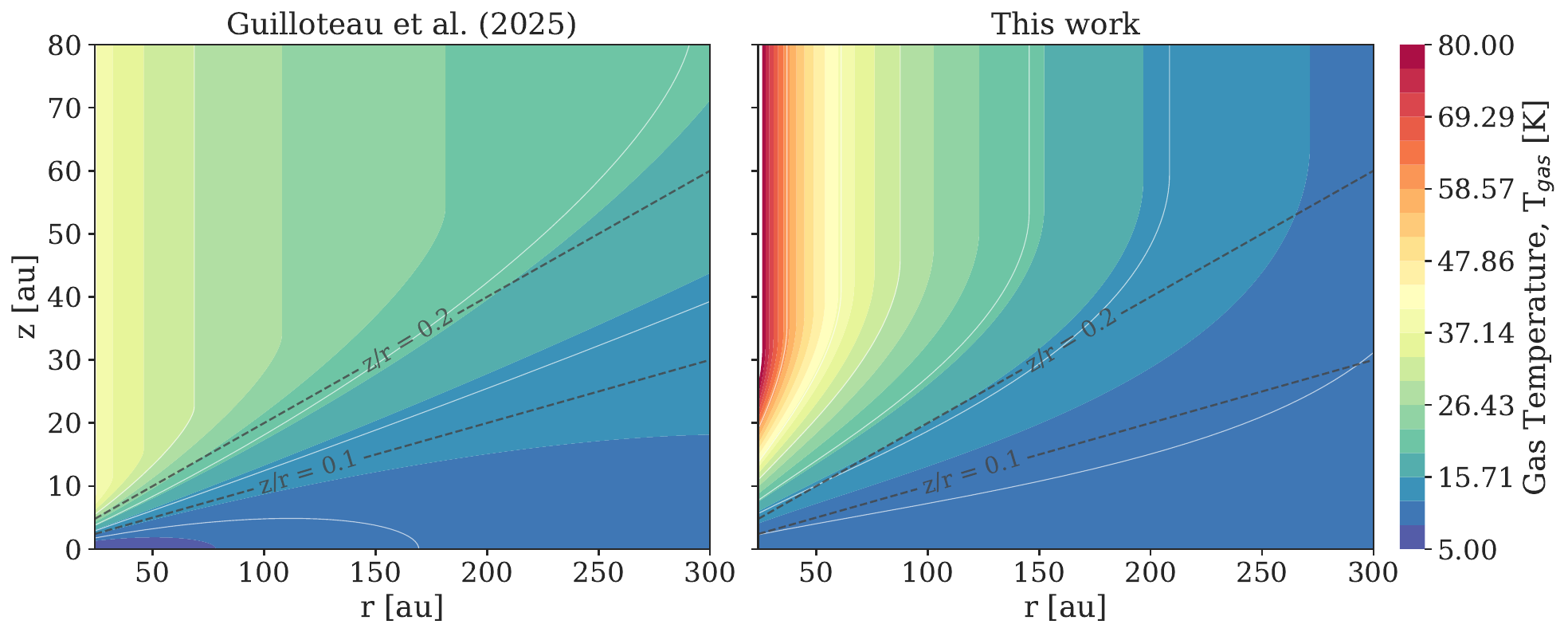}
    \caption{\purple{Comparison of the parametric gas temperature structures adopted in \citet{Guilloteau2025} and in this work. The black contours represent z/r 0.1 and 0.2, while the white contours show temperature levels of 10, 15, 20 and 30 K from the midplane to the upper atmosphere.}
    \label{fig:temp_comp_eodsI_vs_kashayp}}
\end{figure*}


\section{\purple{Locating the Molecular Layer}}
\label{app:layer} 
\begin{figure}
    \centering
    \includegraphics[width=\linewidth]{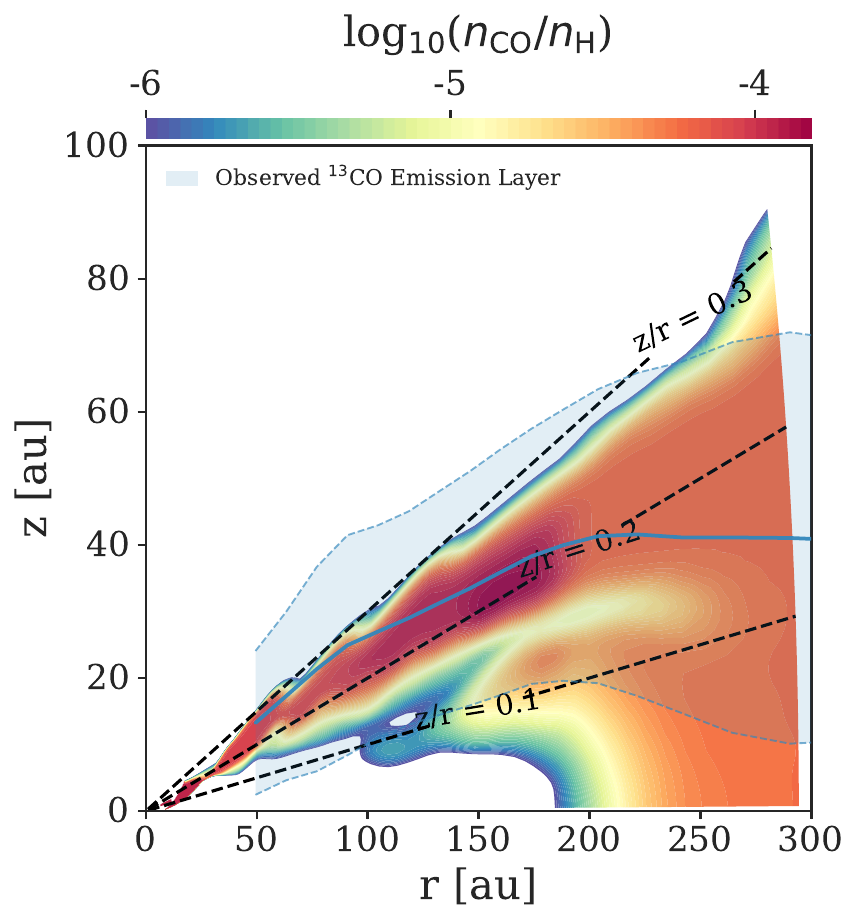}
    \caption{\purple{Two-dimensional distribution of the modelled \ce{CO} abundance, \(n_{\rm CO}/n_{\rm H}\), with the observationally constrained \ce{^{13}CO} emitting layer overplotted. The solid curve shows the fitted emission height \(z_0(r)\), while the shaded region represents the beam-deconvolved vertical FWHM, \(z_0(r)\pm\mathrm{FWHM}_{\rm dec}(r)/2\). Dashed curves indicate constant \(z/r=0.1\), 0.2, and 0.3. The observed \ce{^{13}CO} emitting layer broadly overlaps the region of enhanced modelled \ce{CO} abundance.}}
    \label{fig:co_abun_c13o_tomo}
\end{figure}

\purple{We follow the same procedure as in EODS-III Appendix A.3, determining the mean height and vertical extent from the model tomographies, which can be compared with those in Fig.3 in EODS-III. 
In Figure~\ref{fig:co_abun_c13o_tomo}, the fitted \ce{^{13}CO} emission height, \(z_0(r)\), is shown by the solid curve, while the shaded region spans \(z_0(r)\pm\mathrm{FWHM}_{\rm dec}(r)/2\) and therefore represents the observationally constrained vertical extent of the emitting layer. The comparison shows that, over a substantial fraction of the disk, the observed \ce{^{13}CO} emitting layer is well represented by the region of enhanced modelled \ce{CO} abundance. Despite uncertainties in the beam-deconvolved vertical extent of the emitting layer, particularly where the emission is only marginally resolved, the overall agreement suggests that the model reasonably well reproduces the characteristic location and vertical structure of the molecular layer.}

\section{\purple{CO Abundance, the \thirteenco\ Emission Layer,
and Sensitivity of Molecular Column Densities to
Elemental Abundances and Gas Mass}}
\label{app:gasmass}

\subsection{\purple{2D CO Abundance and the \thirteenco\ Emission
                 Layer}}
\label{app:co_abun}

\purple{Figure~\ref{fig:co_abun_c13o_tomo} shows the two-dimensional
distribution of the modelled CO abundance together with the
observationally constrained \thirteenco\ emission layer.
The map reveals three chemically distinct vertical zones: a cold
midplane ($z \lesssim 10$\,au) where CO is frozen onto grain
surfaces; a warm molecular layer at $z/r \sim 0.1$-$0.2$ hosting
CO abundances of ${\sim}10^{-4}$ relative to hydrogen; and an
irradiated upper atmosphere where photodissociation destroys CO.
The observed \thirteenco\ emitting layer (blue shaded band) sits at
$z/r \approx 0.2$, closely tracing the peak of the modelled CO
abundance, which validates that the chemical model reproduces the
characteristic location and vertical extent of the molecular layer.}

\subsection{\purple{Sensitivity of Molecular Column Densities to
                 Elemental Abundances and Gas Mass}}
\label{app:col_density_sensitivity}

\begin{figure*}[!]
    \centering
    \includegraphics[width=\linewidth]{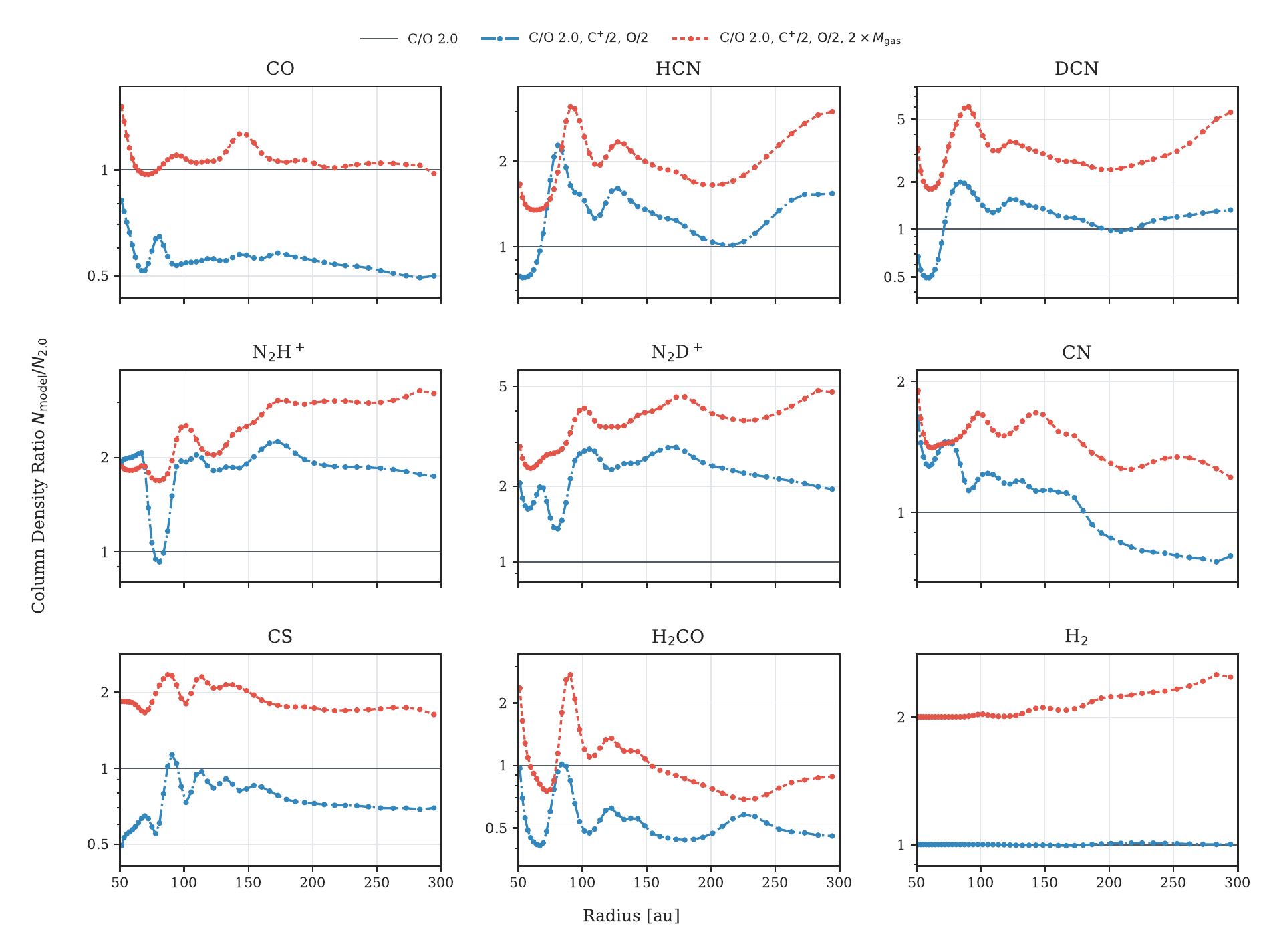}
    \caption{\purple{Column density ratios of nine molecular species
    relative to the reference \texttt{PEGASIS} model, as a function of disk
    radius.
    Blue: C/O-depleted model (C and O halved at fixed C/O);
    red: C/O-depleted $+ 2M_\mathrm{gas}$.
    A ratio of unity (grey line) indicates no change.
    HCN and DCN are suppressed by carbon depletion; \ce{N2D+},
    \ce{N2D+}, and H$_{2}$CO are counter-intuitively enhanced;
    CS responds primarily to gas mass; and CN is least sensitive.
    The H$_{2}$ panel (bottom right) confirms self-consistency:
    blue $\approx 1$ and red $= 2$ at all radii.}}
    \label{fig:col_density_ratios}
\end{figure*}

\purple{Figure~\ref{fig:col_density_ratios} shows the vertically integrated column densities of nine molecular species as a function of radius, normalised to their corresponding reference-model values. The blue curves illustrate the effect of halving the initial elemental C and O abundances at fixed gas mass and $\mathrm{C/O}=2.0$, while the red curves correspond to the same depleted composition with twice the reference gas mass. Elemental depletion alone leaves the \ce{H2} column essentially unchanged (bottom-right panel). Doubling the gas mass, however, increases the \ce{H2} column by a factor of approximately two in the inner disk and up to $2.5$ in the outer disk. The stronger response at larger radii reflects the higher fraction of hydrogen in atomic form in the reference model. The remaining species show distinct responses to changes in elemental abundances and gas mass, as discussed below.}

\purple{\textit{\ce{CO} and \ce{CS}.}
Halving the elemental C and O abundances reduces the CO column density to $0.5$--$0.6$ of its fiducial value over most of the disk, while doubling the gas mass at the depleted composition largely restores the CO profile. CO isotopologues therefore constrain the gas mass only to the extent that the CO abundance is known. In contrast, CS is among the species least sensitive to the elemental C and O budget at a fixed C/O ratio. Its formation through \ce{S + C2 -> C + CS} in the UV-irradiated molecular layer appears to be more sensitive to gas density than to elemental depletion under the conditions explored here. Both CO and CS show a nearly linear response to gas mass, with their column densities approximately doubling when the gas mass is doubled. This shared sensitivity to gas mass, coupled with their contrasting responses to elemental depletion, makes CO and CS the most promising complementary tracers among the species investigated for breaking the gas mass--CO abundance degeneracy. The robustness of this joint constraint, however, depends on the gas-phase sulfur abundance and line excitation conditions.}

\purple{\textit{\ce{N2H+} and \ce{N2D+}.}
Unlike CO, both \ce{N2H+} and \ce{N2D+} are enhanced when the elemental C and O abundances are reduced. \ce{N2H+} is formed primarily through \ce{N2 + H3+ -> H2 + N2H+} and destroyed through \ce{CO + N2H+ -> N2 + HCO+}. The reduction in gas-phase CO suppresses the latter reaction, favouring the accumulation of \ce{N2H+} and subsequently enhancing the formation of \ce{N2D+} through \ce{N2H+ + D -> N2D+ + H}. Doubling the gas mass further enhances the columns of both ions. Importantly, while CO and CS primarily trace the molecular layer, \ce{N2H+} and particularly \ce{N2D+} provide access to colder, CO-depleted regions of the disk, where gas-phase \ce{N2} remains available. Their contrasting response to elemental depletion and ability to probe distinct chemical layers make them valuable complementary tracers, with the \ce{N2D+}/CO column density ratio providing a sensitive diagnostic of CO depletion.}

\purple{\textit{CN, HCN and DCN.}
Elemental depletion also enhances the HCN and DCN columns over much of the disk, whereas the CN column shows a radially dependent response, falling below the fiducial value in the outer disk. The model reaction rates connect these trends through ion--molecule chemistry. With less gas-phase CO to destroy \ce{H3+} and \ce{H2D+}, these ions become more available to react with CN, promoting the formation of the ionic precursors of HCN and DCN. Doubling the gas mass at the depleted composition further enhances both nitriles and raises the CN column above the fiducial value throughout the radial range shown here. Since both elemental depletion and increasing gas mass enhance HCN and DCN, their columns alone cannot readily distinguish between these effects. The distinct radial response of CN, however, provides an additional constraint in a joint fit.}

\purple{\textit{\ce{H2CO}.}
Similar to CO, the \ce{H2CO} column decreases to approximately half its fiducial value over much of the disk upon elemental depletion. The model reaction rates attribute this reduction to less efficient gas-phase formation through reactions of \ce{OH} with \ce{CH2} and \ce{O} with \ce{CH3}, together with reduced grain-surface contributions from the hydrogenation of \ce{HCO}. Doubling the gas mass enhances production, with more efficient grain-surface formation and subsequent release into the gas phase driving a local enhancement. Nevertheless, the outer disk column remains below its fiducial value. The radial \ce{H2CO} profile thus provides an additional constraint on the interplay between gas-phase and grain-surface chemistry.}

\purple{Taken together, the contrasting responses of these species demonstrate the importance of a multi-molecular approach to constraining the disk gas mass. While CO and CS provide the most direct complementary mass constraints, the nitrogen-bearing species and \ce{H2CO} offer additional diagnostics of the underlying chemical environment. Jointly modelling their spatially resolved emission can therefore help break the degeneracy between gas mass and elemental abundances.}

\section{Flux-Based Uncertainties in the Gas and Dust Masses}
\label{app:flux}
\begin{figure*}[!]
    \centering
    \includegraphics[width=\linewidth]{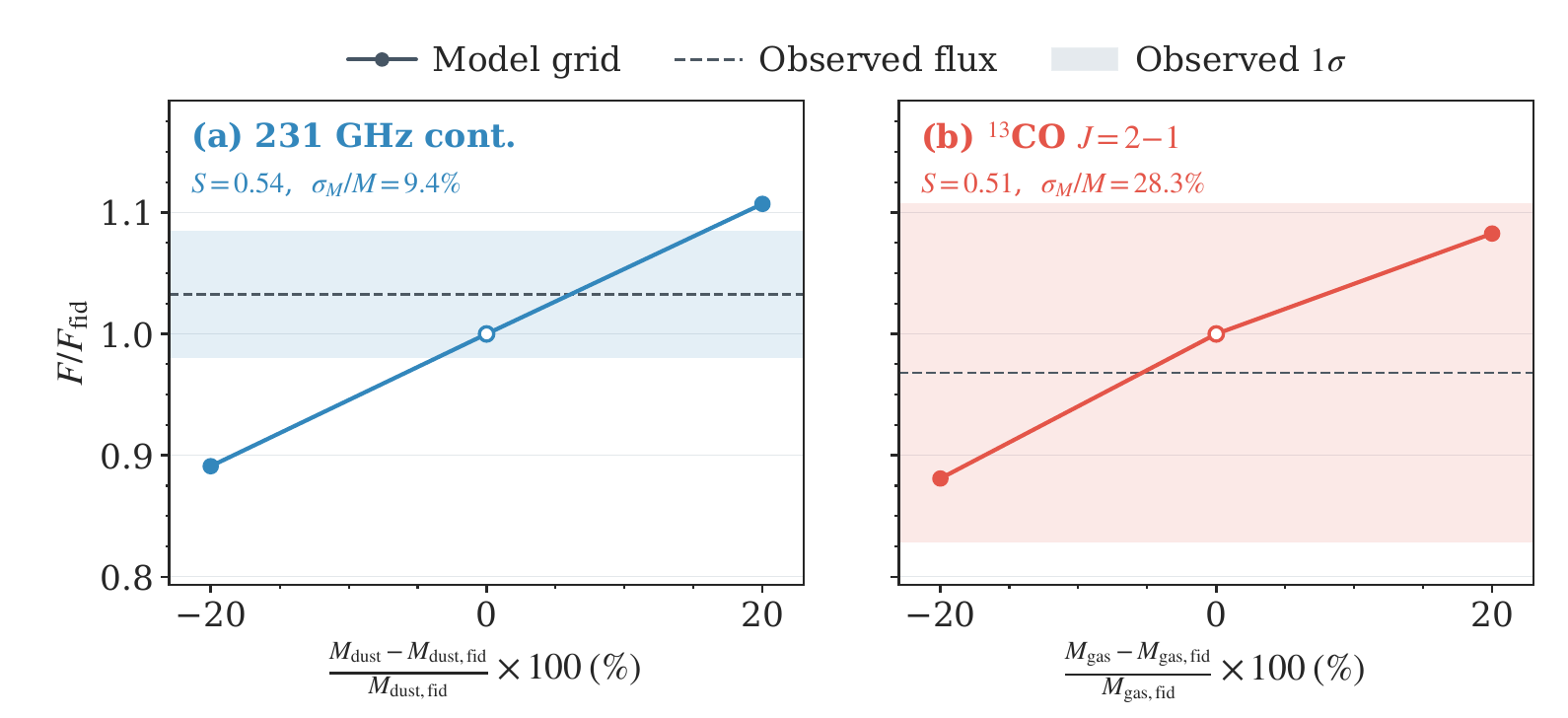}
    \caption{\purple{Sensitivity of the Flying Saucer fluxes to the adopted disk masses. Panel (a) shows the 231 GHz continuum response to a $\pm 20\%$ change in dust mass, and panel (b) shows the \(^{13}\mathrm{CO}\;J=2\!-\!1\) response to the same fractional change in gas mass. Fluxes are normalised to the fiducial model (open circles). Dashed lines show the observed fluxes, and shaded bands show their \(1\sigma\) uncertainties, including calibration. Propagating these flux uncertainties through the logarithmic slopes \(S=d\ln F/d\ln M\) gives local mass uncertainties of 9.4\% for dust and 28.3\% for gas within the adopted model.}}
    \label{fig:flux_based_mass_uncertainity}
\end{figure*}

\purple{We estimated first-order flux-based mass uncertainties by varying the gas and dust masses separately by $\pm20\%$ about the fiducial model. Figure \ref{fig:flux_based_mass_uncertainity} shows the 231 GHz continuum and \(^{13}\mathrm{CO}\;J=2\!-\!1\) fluxes normalized to their fiducial values. We measured the observed and beam-matched synthetic fluxes in the same disk-centred apertures, \(3.8''\times0.9''\) for the continuum and \(5.1''\times1.7''\) for \(^{13}\mathrm{CO}\), with their long axes along the disk. Dashed lines and shaded bands show the observed fluxes and their \(1\sigma\) uncertainties, including calibration. For \(^{13}\mathrm{CO}\), we excluded cloud contaminated 3.1–4.6 km s\(^{-1}\) (LSRK) from both cubes following \citet{Dutrey2025}. We chose 231 GHz for its stronger dust-mass response and smaller adopted calibration uncertainty than at 341 GHz (5\% versus 10\%). C$^{18}$O was the most gas-mass-sensitive line in the grid, but the model ties its abundance distribution to that of \(^{13}\mathrm{CO}\) through a fixed isotope ratio. We therefore based the gas-mass estimate on \(^{13}\mathrm{CO}\), which is expected to emit in the same layer as CO. All three gas models fall within the observed \(1\sigma\) flux band. We estimated the logarithmic slope \(S=\ln(F_{+20\%}/F_{-20\%})/\ln(1.2/0.8)\) and propagated flux errors to mass using \(\sigma_M/M\simeq(\sigma_F/F)/|S|\) \citep{Taylor1997}. Combining off-source aperture scatter and calibration in quadrature gives flux uncertainties of 5.05\% at 231 GHz and 14.4\% for \(^{13}\mathrm{CO}\). With slopes of 0.54 and 0.51, these yield mass uncertainties of 9.4\% and 28.3\%. We quote about 10\% (\(1.2\times10^{-5}\,M_\odot\)) for dust and 28\% (\(5.1\times10^{-4}\,M_\odot\)) for gas, conditional on the adopted model.}

\end{document}